\documentclass[acmsmall]{acmart}
\usepackage{wasysym}
\usepackage[T1]{fontenc}
\usepackage{graphicx}
\usepackage[table]{xcolor}
\usepackage{booktabs}
\usepackage{subfig} 
\usepackage{algorithm2e}
\usepackage{algpseudocode}
\usepackage{siunitx}
\usepackage{threeparttable}
\usepackage{makecell}
\usepackage{multirow}
\usepackage{tikz}
\usepackage{orcidlink}
\usepackage{bbm} 

\def\placeh{CoQMoE-FS}

\begin{document}

\title[CoQMoE-FS]{CoQMoE-FS: Towards Full-Stack Acceleration of Mixture-of-Experts Vision Transformers on FPGA via Deep Algorithm-Hardware Co-Design}
\thanks{Extension of Conference Paper. This manuscript extends the conference paper ``CoQMoE: Co-Designed Quantization and Computation Orchestration for Mixture-of-Experts Vision Transformer on FPGA~\cite{dong2025coqmoe}'' published in [Euro-Par: International European Conference on Parallel and Distributed Computing, 2025]. Compared with the conference version, this submission adds more than 30\% new material,
including an expanded full-stack algorithm-hardware co-design framework, new mixed-precision
quantization and routing studies, and substantially expanded experimental comparisons and ablation results.}
\author{Jiale Dong}
\affiliation{%
  \institution{University of Science and Technology of China}
  \city{Hefei}
  \country{China}
}
\email{djl190011@mail.ustc.edu.cn}

\author{Wenqi Lou}
\affiliation{%
  \institution{Suzhou Institute for Advanced Research, University of Science and Technology of China}
  \city{Suzhou}
  \country{China}
}

\author{Hao Wu}
\affiliation{%
  \institution{University of Science and Technology of China}
  \city{Hefei}
  \country{China}
}

\author{Zihao Wang}
\affiliation{%
  \institution{University of Science and Technology of China}
  \city{Hefei}
  \country{China}
}

\author{Zhendong Zheng}
\affiliation{%
  \institution{University of Science and Technology of China}
  \city{Hefei}
  \country{China}
}

\author{Teng Wang}
\affiliation{%
  \institution{Suzhou Institute for Advanced Research, University of Science and Technology of China}
  \city{Suzhou}
  \country{China}
}

\author{Lei Gong}
\affiliation{%
  \institution{University of Science and Technology of China}
  \city{Hefei}
  \country{China}
}

\author{Chao Wang}
\affiliation{%
  \institution{University of Science and Technology of China}
  \city{Hefei}
  \country{China}
}

\author{Xuehai Zhou}
\affiliation{%
  \institution{University of Science and Technology of China}
  \city{Hefei}
  \country{China}
}

\begin{abstract}
Mixture-of-Experts Vision Transformers (MoE-ViTs) improve model capacity by sparsely routing tokens to selected experts, but the resulting dynamic token-to-expert assignment introduces irregular workloads that are difficult to execute efficiently on FPGA accelerators. Existing MoE optimization methods are largely developed for decoder-style Transformers, where expert invocation frequency is closely tied to off-chip loading cost. In contrast, encoder-style MoE-ViTs process tokens in parallel and exhibit a fundamentally different execution pattern, making frequency-driven optimization insufficient for jointly capturing quantization sensitivity and hardware cost.
In this paper, we propose~\placeh, a full-stack FPGA acceleration framework for encoder-style MoE-ViTs. On the algorithm side, we build a reparameterization-based post-training quantization pipeline, introduce an expert-wise hybrid sensitivity metric for mixed-precision expert quantization, and further develop a confidence-aware dynamic Top-1/Top-2 routing policy. On the hardware side, we design an Expert-Centric Scheduling (ECS) strategy together with a decoupled accelerator architecture, featuring expert-batched execution, fused streaming attention, and hardware-friendly low-bit execution support. 

As a complete co-designed system, under the MoE-ViT workload, CoQMoE-FS achieves up to 29.8 GOPS/W on U280 and 38.639 GOPS/W on ZCU102, delivering 1.54$\times$--3.25$\times$ higher energy efficiency than GPU baselines and 7.99$\times$ over prior accelerators. On top of this full-stack baseline, the mixed-precision and dynamic-routing extensions further reduce the MoE workload by about 30\% with less than 5\% accuracy degradation. Our implementation will be open-sourced.

\end{abstract}

\maketitle
\renewcommand{\shortauthors}{Jiale Dong, Wenqi Lou et al.}
\section{Introduction}

Mixture-of-Experts (MoE) originated as a conditional computation framework that dates back to early ensemble and gating-based learning, where an input-dependent router selects a subset of specialized experts to handle different regions of the data distribution. With the resurgence of large-scale deep learning, MoE was revisited as a practical scaling strategy for neural networks, and has recently become a powerful paradigm for Transformer-based models~\cite{riquelme2021scaling,aaai22_moevit,chen2023adamv,liu2021swin,aspdac24_swat,kim2024monde}.Meanwhile, Vision Transformers (ViTs) have become a prevailing backbone for visual recognition tasks, including image classification, detection, and segmentation~\cite{dosovitskiy2020image,chen2022dearkd, yun2024shvit}. Recent works further extend MoE to ViTs, forming MoE-ViTs that improve accuracy by sparsely routing image tokens to multiple experts within feed-forward blocks~\cite{2021_VMoE, fan2022m3vit,dong2025moe}. 

However, extending MoE to ViTs introduces substantial challenges for efficient hardware execution. Unlike standard ViTs with regular, layer-static dataflows, token-wise Top-$K$ gating in MoE-ViTs results in input-dependent expert selection and irregular weight access: each token may be routed to a different expert, forcing frequent expert-weight fetching from off-chip memory and thereby undermining the effectiveness of conventional patch-by-patch ViT accelerators~\cite{dong2023heatvit,ye2023accelerating, glvlsi24_qin, liu2023efficientvit,lou2021octcnn}. Although decoder-style MoE Transformers (e.g., LLMs) are also computation- and memory-intensive and thus benefit from quantization and specialized accelerators, their optimization strategies are tightly coupled with autoregressive decoding. In particular, many mixed-precision and scheduling heuristics rely on per-step expert invocation frequency as a proxy for dominant off-chip traffic and quantization impact, which implicitly assumes a sequential, step-by-step execution pipeline. 

In contrast, MoE-ViTs process the tokens of an image in parallel; accordingly, our study shows that experts can be invoked in a regular and batched fashion on vision-oriented FPGA accelerators under our proposed Expert-Centric Scheduling (ECS) strategy. Consequently, routing frequency is no longer a reliable indicator of either expert quantization sensitivity or the dominant bandwidth/on-chip resource costs: we observe that heavily routed experts can often tolerate more aggressive quantization, whereas a smaller set of rarely activated yet fragile experts benefits more from higher precision, contradicting frequency-driven mixed-precision assumptions.

This mismatch raises two key questions: (i) how to characterize expert importance and quantization sensitivity in encoder-style MoE-ViTs beyond routing frequency, such that the metric remains faithful under parallel token processing; and (ii) how to jointly determine per-expert bit-widths and routing/execution policies in a hardware-aware manner, explicitly accounting for FPGA constraints such as on-chip weight residency (BRAM/URAM capacity), bit-packing and alignment, and off-chip bandwidth and buffering schedules. 
Addressing these questions requires a closed-loop co-design across algorithm, model, and hardware: the routing and precision decisions are made with explicit awareness of their memory-traffic and on-chip resource costs, while the accelerator dataflow and buffering are in turn tailored to exploit the induced regularity and reuse under ECS. 

In this work, we propose a deep algorithm-hardware co-designed framework for MoE-ViTs on FPGA. On the algorithm side, we build upon reparameterization-based post-training quantization for post-LayerNorm and post-Softmax activations, and further introduce an expert-wise hybrid sensitivity metric to guide mixed-precision expert quantization, together with a confidence-aware dynamic Top-1/Top-2 routing policy to balance accuracy and efficiency. On the hardware side, we develop an Expert-Centric Scheduling strategy that transforms irregular token-wise routing into regular expert-batched execution, and realize it with a decoupled accelerator architecture consisting of a fully streaming attention kernel and a reusable linear kernel shared by dense FFNs and sparse experts. This co-design jointly optimizes routing, quantization, dataflow, and low-bit execution efficiency under FPGA resource and bandwidth constraints.

The main contributions of this work are summarized as follows:
\begin{itemize}
    \item We identify why frequency-driven mixed-precision heuristics (effective for decoder-style MoE) do not transfer to encoder-style MoE-ViTs, and propose an Expert-Centric Scheduling strategy on FPGA to expose execution-aware quantization opportunities.
    \item We develop a reparameterization-based PTQ pipeline for post-LayerNorm and post-Softmax activations, and propose an expert-wise hybrid sensitivity metric that fuses routing probabilities with gradient statistics to guide accuracy-driven mixed-precision allocation.
    \item We perform hardware-conscious bitwidth exploration for MoE experts and adopt LUT-friendly dequantization/bit-packing to make low-bit expert execution efficient on FPGA.
    \item We introduce a confidence-aware dynamic Top-1/Top-2 routing policy compatible with hardware execution and mixed precision, and demonstrate end-to-end gains on MoE-ViT of up to 29.8~GOPS/W on U280 and 38.639~GOPS/W on ZCU102, yielding 1.54$\times$--3.25$\times$ higher energy efficiency than GPU baselines and 7.99$\times$ over prior accelerators.
\end{itemize}

\section{Background and Motivation}
\subsection{Mixture-of-Experts Vision Transformer (MoE-ViT)}
\label{subsec:moe_vit}
\begin{figure}[t]
\centering
\includegraphics[width=.8\textwidth]{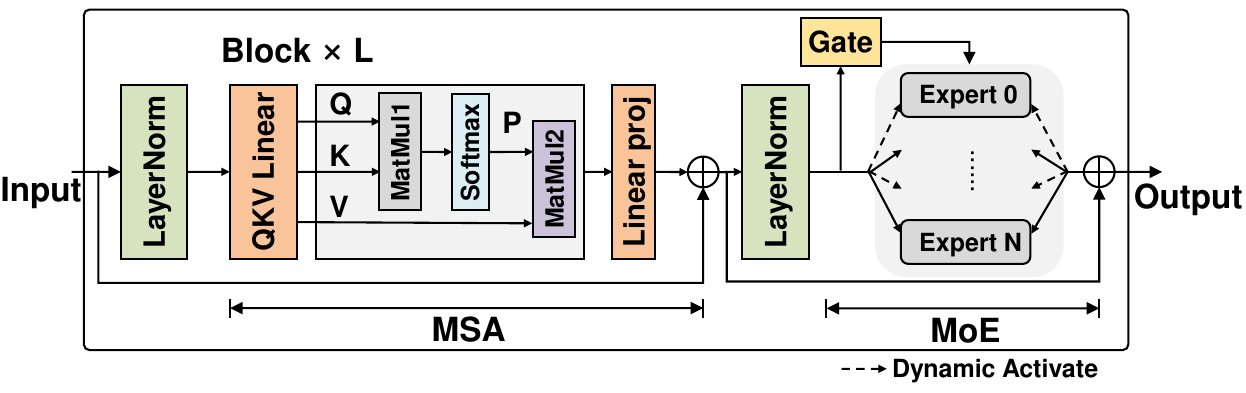}
\caption{The architecture of MoE-ViT that includes multiple
 Transformer blocks. Selected MLP blocks are replaced by MoE blocks.} \label{fig:V-MoE}
\end{figure}
The Vision Transformer (ViT)\cite{dosovitskiy2020image} architecture processes input images by partitioning them into \( N \) flattened 2D patches, which are linearly projected into a sequence of \( D \)-dimensional embeddings \(\mathbf{X}_0 \in \mathbb{R}^{N \times D}\). These embeddings undergo hierarchical processing through \( L \) Transformer blocks, each containing a Multi-Head Self-Attention (MSA) module and a Multi-Layer Perceptron (MLP) module, with Layer Normalization (LayerNorm) and residual connections.



The MSA module performs the following computations on the activation $ X' $ obtained from the LayerNorm output:
\begin{equation}
\mathbf{Q}_i, \mathbf{K}_i, \mathbf{V}_i = \mathbf{X}' \mathbf{W}^{qkv}_i + \mathbf{b}^{qkv}_i
\end{equation}
\begin{equation}
\mathbf{P}_i = \text{Softmax}\left( \frac{\mathbf{Q}_i \mathbf{K}_i^\top}{\sqrt{D_h}} \right) ,\quad \mathbf{A}_i =\mathbf{P}_i\mathbf{V}_i ,\quad \text{MSA}(\mathbf{X}') = \mathbf{A} \mathbf{W}^o + \mathbf{b}^o
\label{attention}
\end{equation}
where $ \mathbf{W}^{qkv}_i \in \mathbb{R}^{D \times 3D_h} $, $ \mathbf{b}^{qkv}_i \in \mathbb{R}^{3D_h} $, $ \mathbf{W}^o \in \mathbb{R}^{hD_h \times D} $, $ \mathbf{b}^o \in \mathbb{R}^D $, $\mathbf{A} = [\mathbf{A}_0,\cdots \mathbf{A}_h ]$, $h$ is the number of the attention heads and $D_h$ is the feature size of each head.

The MLP module enhances feature expressivity through dimension expansion and non-linear activation, $\mathbf{Y}'$is the output obtained after applying LayerNorm to the output $Y$ of MSA:
\begin{equation}
\text{MLP}(\mathbf{Y}') = \text{GELU}(\mathbf{Y}' \mathbf{W}^1 + \mathbf{b}^1) \mathbf{W}^2 + \mathbf{b}^2
\end{equation}
where \( \mathbf{W}^1 \in \mathbb{R}^{D \times 4D} \)and \( \mathbf{W}^2 \in \mathbb{R}^{4D \times D} \).

MoE-ViT~\cite{2021_VMoE, fan2022m3vit} extends this framework by replacing selected MLP layers with Mixture-of-Experts (MoE) blocks. As shown in Fig.~\ref{fig:V-MoE}, each MoE block comprises \( m \) expert networks \(\{E_j\}_{j=1}^m\). A trainable gating network \( G: \mathbb{R}^D \to \mathbb{R}^m \) dynamically assigns weights to experts per input token \(\mathbf{y}_n \in \mathbf{Y}' \):
\begin{equation}
G(\mathbf{y}_n) = \text{Softmax}(\text{Top}_k(\mathbf{y}_n \mathbf{W}^g + \mathbf{b}^g))
\end{equation}
where \( \mathbf{W}^g \in \mathbb{R}^{D \times m} \), \( \mathbf{b}^g \in \mathbb{R}^m \), and \(\text{Top}_k\) retains the \(k\) largest values (typically \(k=1\) or \(2\)). The final output aggregates activated experts:
\begin{equation}
\text{MoE}(\mathbf{y}_n) = \sum_{j=1}^m G_j(\mathbf{y}_n) \cdot E_j(\mathbf{y}_n)
\end{equation}

This conditional computation induces sparsity by activating only task-relevant experts during inference. The architecture preserves ViT's global receptive field while enhancing model capacity without proportional increases in computational load.

\subsection{Model Quantization for Vision Transformers}
\label{subsec:quant_background}

Quantization reduces memory footprint and computation cost by representing weights and activations with low-bit integers, which is particularly appealing for FPGA deployment where memory bandwidth and on-chip resources are often the key bottlenecks. For a real-valued tensor $\mathbf{x}$, a symmetric uniform quantizer can be written as
\begin{equation}
\label{eq:uniform_quant}
\hat{\mathbf{x}} = \mathrm{clip}\!\left( \mathrm{round}\!\left(\frac{\mathbf{x}}{s}\right), -Q_{\max}, Q_{\max} \right), \quad
\mathbf{x}_{\text{dequant}} = s \cdot \hat{\mathbf{x}},
\end{equation}
where $s$ is the scaling factor and $Q_{\max}$ depends on the target bit-width. In contrast, asymmetric quantization introduces a zero-point $z$ to better align the quantized range with shifted distributions:
\begin{equation}
\label{eq:asym_quant}
\hat{\mathbf{x}} = \mathrm{clip}\!\left( \mathrm{round}\!\left(\frac{\mathbf{x}}{s}\right) + z, 0, Q_{\max} \right), \quad
\mathbf{x}_{\text{dequant}} = s \cdot (\hat{\mathbf{x}} - z).
\end{equation}

The hardware advantage of symmetric quantization becomes evident when examining the dequantization complexity in matrix multiplication. Consider $\mathbf{X}\mathbf{W}$ with quantized operands. Asymmetric quantization induces additional correction terms:
\begin{equation}
\label{eq:asym_mm_expand}
\mathbf{X}\mathbf{W} = s_x s_w \left(\mathbf{X}_q \mathbf{W}_q - z_x \mathbf{1}\mathbf{W}_q - z_w \mathbf{X}_q \mathbf{1} + z_x z_w \mathbf{1}\mathbf{1}\right),
\end{equation}
where $\mathbf{X}_q$ and $\mathbf{W}_q$ are integer tensors and $\mathbf{1}$ denotes an all-ones vector/matrix with compatible dimensions. In comparison, symmetric quantization reduces the computation to a single integer GEMM followed by scaling:
\begin{equation}
\label{eq:sym_mm}
\mathbf{X}\mathbf{W} = s_x s_w \, \mathbf{X}_q \mathbf{W}_q.
\end{equation}
This simplification reduces on-chip arithmetic overhead and facilitates operator fusion on FPGAs, while asymmetric quantization can be more robust to strongly shifted or skewed distributions at the expense of extra hardware cost.

For specialized value distributions, such as the power-law characteristics exhibited by post-softmax activations, non-uniform logarithmic quantization demonstrates superior information preservation capabilities. The $\log_2$ quantizer can be formulated as:
\begin{equation}
   X_q = \mathrm{clip}\left(\left\lfloor -\log_2\frac{X}{s} \right\rceil, -2^{b-1}, 2^{b-1}-1\right), \quad \hat{X} = s \cdot 2^{-X_q}
\end{equation}

\subsection{Specific MoE Optimization}
\label{subsec:moe_decoder}

Prior MoE optimizations are largely developed for decoder-style Transformers, where experts are fetched on demand during autoregressive decoding and off-chip expert loading dominates latency and bandwidth~\cite{kim2024monde, sarkar2023edge}. 
Accordingly, recent works often use routing frequency as a proxy for both expert importance and hardware cost, guiding mixed-precision allocation and expert-aware scheduling~\cite{tang2024hobbit,lin2024flame}. 
However, encoder-style MoE-ViTs process tokens in parallel and can admit an Expert-Centric Scheduling strategy mode on vision-oriented FPGA accelerators, in which experts are invoked regularly, and the cost structure differs fundamentally from step-wise expert fetching. 
As a result, frequency-driven heuristics no longer reliably reflect either quantization sensitivity or the dominant bandwidth/on-chip resource costs in MoE-ViTs, motivating an expert-wise mixed-precision and execution co-design tailored to encoder-style models.

\section{Quantization and Dynamic Routing for Encoder-based MoE models}
\label{sec:codesign}
MoE inference incurs substantial reordering and memory-traffic overhead due to token-to-expert routing, while different operators (e.g., attention versus linear/expert layers) exhibit fundamentally different reuse patterns and bandwidth pressures. Consequently, neither static kernel optimizations nor standalone quantization schemes can reliably translate into realizable, system-level gains. To this end, this chapter establishes an execution-aware co-optimization flow that (i) aligns quantization primitives with the target execution interfaces and (ii) couples mixed-precision expert configuration with runtime routing decisions, thereby jointly improving efficiency and accuracy under deployment constraints.

\subsection{Expert-Centric Scheduling strategy of MoE-ViT}
\label{subsec:exec_model}

\begin{figure}[t]
  \centering
  \subfloat[System-level overview.\label{fig:exec_overview}]{
    \includegraphics[width=0.42\linewidth]{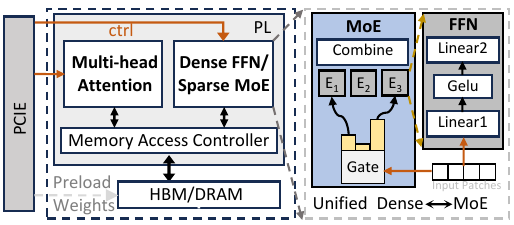} 
  }\hfill
  \subfloat[Consolidated execution enabled by Expert-Centric Scheduling.\label{fig:expert_exec}]{
    \includegraphics[width=0.5\linewidth]{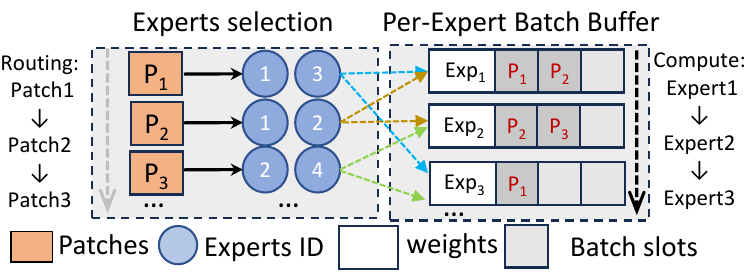}
  }
  \caption{The Expert-Centric Scheduling paradigm for MoE-ViT, showcasing the transition from system-level orchestration to consolidated expert execution.}
  \label{fig:batch_resident_exec}
\end{figure}

In encoder-style ViTs, an input image is tokenized into a sequence of patches. 
From an execution perspective, attention and linear/MoE layers exhibit distinct dependency patterns: linear/FFN/expert computation is token-independent once weights are available, whereas self-attention couples all tokens within a sequence (or window) through the $QK^{\top}$ reduction and value aggregation. 
This asymmetry motivates different execution organizations for the two components.

To handle this, Fig.~\ref{fig:exec_overview} summarizes the system-level execution organization of \placeh. 
We decouple the pipeline into an attention-oriented kernel and a reusable linear kernel, enabling each part to adopt a dataflow that best matches its characteristics. 
Notably, an MoE layer shares the same linear compute structure as a standard FFN. The main difference lies in routing, where patches are dynamically assigned to a small subset of experts and must be reorganized for efficient execution. 

These observations naturally motivate our proposed Expert-Centric Scheduling (ECS) model (As shown in Fig.~\ref{fig:expert_exec}), which converts routing-induced irregularity into regular expert-batched execution via token-to-expert binning and queue-based dispatch. In detail, we first route all tokens in the batch and perform \emph{token-to-expert binning}, i.e., grouping tokens by their selected experts, and then invoke each expert in a batched manner to maximize weight reuse. After that, tokens selected for the same expert are appended to a compact dispatch queue, so that the expert weights are loaded once and reused by all queued tokens. 
In this way, ECS amortizes expert weight transfers across all routed tokens, largely eliminating redundant reloads within a batch and effectively transforming routing frequency into the per-expert batch size (i.e., the number of tokens executed by each expert). This transformation also establishes a clean execution basis for subsequent expert-wise quantization and confidence-aware dynamic routing, as both can be formulated and applied at the granularity of per-expert token batches.

\subsection{Quantization and Routing Co-Design}
\label{subsec:quant_codesign}
\begin{figure}[t]
\centering
\includegraphics[width=.8\textwidth]{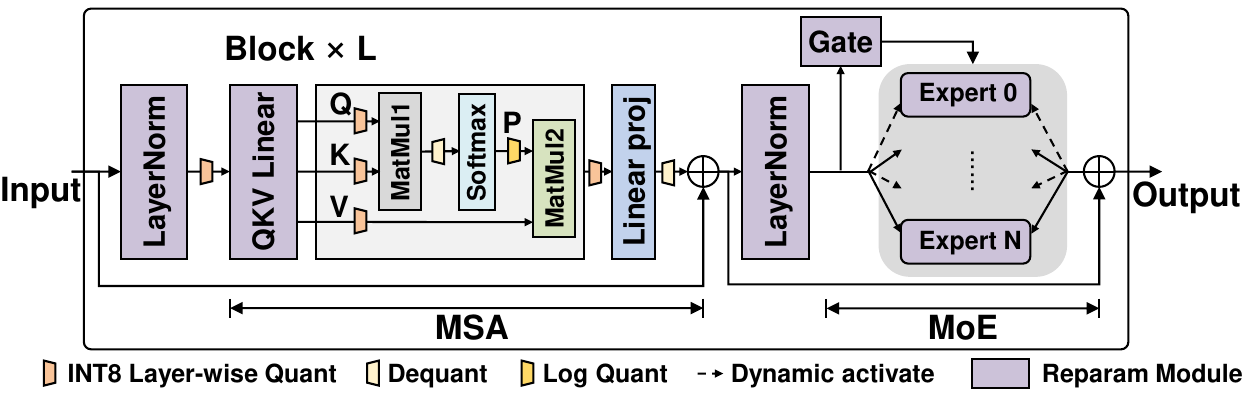}
\caption{Reparameterization-Based Quantization Scheme} \label{fig:Quant Scheme}
\end{figure}

Under the ECS model introduced in Section~\ref{subsec:exec_model}, we next examine the dominant costs that arise under this regularized dataflow. 
When expert weights and activations are streamed and reused on-chip, MoE computation is largely regularized into FFN-style linear execution, differing mainly in the routed subsets of tokens processed by each expert. 
As a result, off-chip bandwidth is no longer guaranteed to be the universally dominant bottleneck even for MoE inference; instead, the dominant cost can shift across operators and execution contexts, depending on the balance between arithmetic intensity and memory traffic. 
This motivates a more robust, hardware-friendly quantization design that preserves accuracy under aggressive compression while remaining compatible with streaming execution, so as to effectively reduce overall cost across both bandwidth- and compute-sensitive regimes.

To ensure quantization accuracy, we adopt customized quantizers tailored to the distribution characteristics of different activations. Reparameterization techniques are then employed to convert complex quantizers into hardware-friendly implementations. The entire quantization framework is illustrated in Fig.~\ref{fig:Quant Scheme}. Specialized quantization schemes are designed for the unique distributions of post-LayerNorm and post-Softmax activations, while INT8 symmetric quantization is applied to other linear layers.

In the following, we first present the reparameterization-based quantization schemes for post-LayerNorm and post-Softmax activations (Sections~\ref{subsec:reparameterization} and~\ref{subsec:post_softmax_quant}). We then introduce a sensitivity-guided mixed-precision design for MoE experts to minimize traffic under a given accuracy budget (Section~\ref{subsec:mixed_prec}). Finally, we specify a bit-width-aware dynamic Top-1 policy that leverages the above mixed-precision configuration to achieve an accuracy-efficiency trade-off at runtime (Section~\ref{subsec:dynamic_top1}).

\subsubsection{Reparameterization-Based Post-LayerNorm Quantization}  
\label{subsec:reparameterization}  
\begin{figure}[t]
\centering
\includegraphics[width=0.9\textwidth]{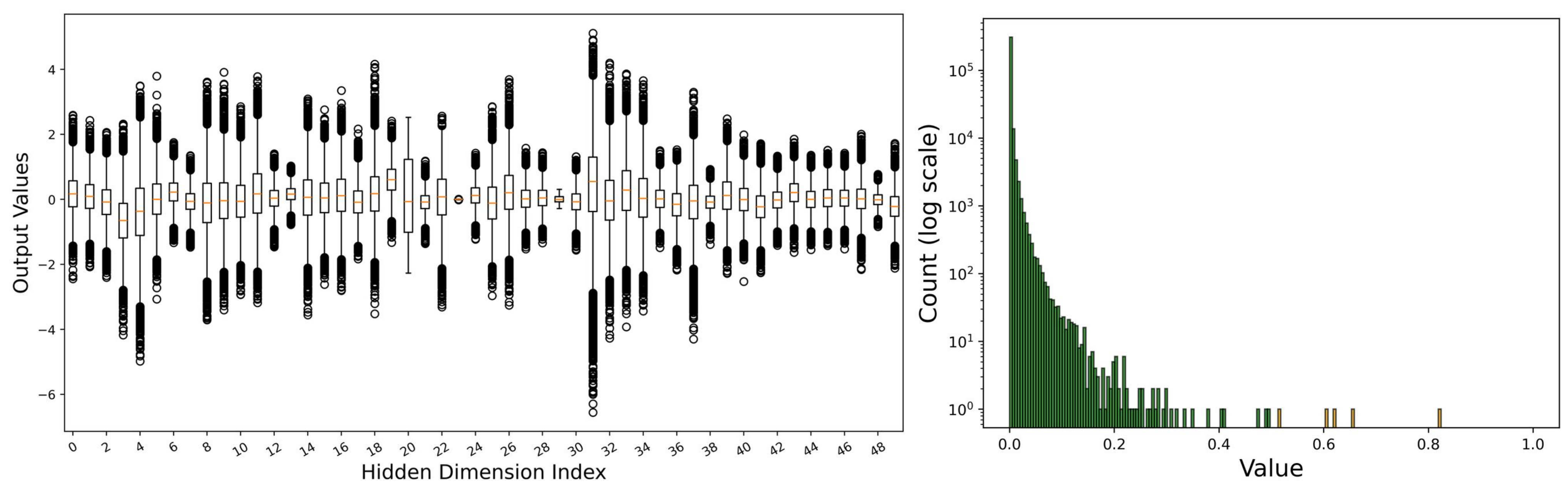}

\caption{Visualization of activation distributions from the first layer of ViT-Base.
Left: The post-LayerNorm activations exhibit strong inter-channel variance and asymmetric distribution.
Right: The post-Softmax activations follow a heavy-tailed distribution, with most values near zero and a few near one.}
\label{fig:activations}\
\end{figure}

As demonstrated in Figure \ref{fig:activations}, post-LayerNorm activations exhibit significant inter-channel variance and a non-symmetric distribution relative to zero. Although per-channel asymmetric quantization offers improved quantization error reduction, its reliance on dedicated hardware and increased computational overhead constrain its widespread application. To address this issue, we propose a reparameterization strategy that converts the per-channel asymmetric quantization of post-LayerNorm activations into a hardware-friendly per-layer symmetric quantization.

Given the LayerNorm output $\mathbf{X} \in \mathbb{R}^{N \times D}$, we first perform per-channel asymmetric quantization to obtain the channel-specific scale factors $\boldsymbol{s} \in \mathbb{R}^D$ and zero points $\boldsymbol{z} \in \mathbb{Z}^D$.
To convert these into the per-layer symmetric quantization scale factor $\tilde{s} = \mathbb{E}[\boldsymbol{s}]$, we define the transformation factors as
\begin{equation}
\boldsymbol{r_1} = \frac{\tilde{s}}{\boldsymbol{s}}, \quad \boldsymbol{r_2} = \boldsymbol{z} - 2^{b-1}\cdot\boldsymbol{1},
\end{equation}
where \(\boldsymbol{1}\) denotes a vector of ones. Reparameterizing the LayerNorm parameters adapts the distribution of \(\mathbf{X}\) to the unified scale factor \(\tilde{s}\) required for per-layer symmetric quantization.

Specifically, the LayerNorm parameters are updated via bias correction and parameter adjustment as follows:
\begin{equation}
\boldsymbol{\beta}' = \frac{\boldsymbol{\beta} + \boldsymbol{s} \odot \boldsymbol{r_2}}{\boldsymbol{r_1}}, \quad
\boldsymbol{\gamma}' = \frac{\boldsymbol{\gamma}}{\boldsymbol{r_1}},
\end{equation}
where \(\odot\) denotes the Hadamard product. Consequently, the transformed output is given by

\begin{equation}
\mathbf{X}' = \bigl(\mathbf{X} + \boldsymbol{s} \odot \boldsymbol{r_2}\bigr) \oslash \boldsymbol{r_1},
\end{equation}
with \(\oslash\) indicating element-wise division applied column-wise using the corresponding elements of \(\boldsymbol{r_1}\).

To preserve computational equivalence in the subsequent linear layer, an inverse transformation is applied to the weight matrix \(\mathbf{W}\) and bias vector \(\mathbf{b}\). Through equivalent transformations, we have
\begin{equation}
\mathbf{X}\mathbf{W} + \mathbf{b} = \mathbf{X}'\bigl(\operatorname{diag}(\boldsymbol{r_1}) \mathbf{W}\bigr) + \Bigl(\mathbf{b} - \mathbf{W}^T\bigl(\boldsymbol{s} \odot \boldsymbol{r_2}\bigr)\Bigr)
\end{equation}
Thus, to ensure that the output of the next linear layer remains invariant, we update the parameters as
\begin{equation}
\mathbf{W}' = \operatorname{diag}(\boldsymbol{r_1}) \mathbf{W}, \quad \mathbf{b}' = \mathbf{b} - \mathbf{W}^T\bigl(\boldsymbol{s} \odot \boldsymbol{r_2}\bigr)
\end{equation}

In the MoE architecture, a similar compensation mechanism is synchronously applied to the first linear layer of experts and the gating network for all experts:
\begin{equation}
{\mathbf{W}^{E_i}_{fc1}}' = \operatorname{diag}(\boldsymbol{r_1}) \mathbf{W}^{E_i}_{fc1}, \quad {\mathbf{b}^{E_i}_{fc1}}' = \mathbf{b}^{E_i}_{fc1} - \Bigl({\mathbf{W}^{E_i}_{fc1}}\Bigr)^T\bigl(\boldsymbol{s} \odot \boldsymbol{r_2}\bigr)
\end{equation}
\begin{equation}
\mathbf{W}_{gate}' = \operatorname{diag}(\boldsymbol{r_1}) \mathbf{W}_{gate}, \quad \mathbf{b}_{gate}' = \mathbf{b}_{gate} - \mathbf{W}_{gate}^T\bigl(\boldsymbol{s} \odot \boldsymbol{r_2}\bigr)
\end{equation}

Analogous adjustments are applied to the parameters \(\mathbf{W}_{fc1}\) in the MLP and \(\mathbf{W}_{qkv}\) in MSA.

Through this reparameterization strategy, we transform per-channel asymmetric quantization into a hardware-friendly per-layer symmetric quantization scheme, thereby retaining the inference acceleration benefits of per-layer symmetric quantization with only a marginal degradation in performance compared to per-channel asymmetric quantization.

\subsubsection{Reparameterization-Based Post-Softmax Quantization}  
\label{subsec:post_softmax_quant}  

In vision transformers, Softmax operations map attention scores to probability distributions within $(0,1)$. As shown in Fig.~\ref{fig:activations}, post-Softmax activations exhibit heavy-tailed distributions where over 99\% of values are below 0.3, while the remaining 1\% near 1.0 carry critical semantic information. Conventional clipping strategies fail to preserve these high-value components.

The non-uniform quantizer effectively quantizes post-softmax activations. We define the \(\log_{\sqrt{2}}\) quantizer as follows:  

\begin{equation}
    \mathbf{A}_q = \text{clip}\left(\left\lfloor -\log_{\sqrt{2}} \mathbf{A} \right\rceil, 0, 2^b - 1\right)
\end{equation}

To facilitate hardware implementation, we optimize the softmax computation process. In particular, this reformulation matches the streaming and kernel-fused attention pipeline described in Section~\ref{subsec:dataflow}, where the softmax statistics and normalization are absorbed into the $QK^{\top}$ and $PV$ dataflow to avoid materializing full-precision intermediate activations.
Specifically, we quantize the softmax numerator (i.e., the exponentiated scores before normalization), whose range lies in $(0,1)$ after rescaling; consequently, the scaling factor $\boldsymbol{s}$ can be set to 1.

Compared to the \(\log_2\) quantizer, the \(\log_{\sqrt{2}}\) quantizer offers higher precision but is hardware-unfriendly due to complex logarithmic computations. We reparameterize it into a more hardware-efficient form.
\begin{align}
    \mathbf{A}_q &= \text{clip}\left(\left\lfloor -2 \log_2 \mathbf{A} \right\rceil, 0, 2^b - 1\right) \\
    \widehat{\mathbf{A}} &= 2^{-\frac{\mathbf{A}_q}{2}} = 
    \begin{cases} 
    2^{-k}, & \mathbf{A}_q = 2k \\
    2^{-(k+1)}, & \mathbf{A}_q = 2k + 1
    \end{cases}
    \quad \text{for } k \in \mathbb{Z} \nonumber \\
    &= 2^{\left\lfloor -\frac{\mathbf{A}^{(Z)}}{2} \right\rfloor} \cdot \left[ \mathbbm{1}(\mathbf{A}^{(Z)}) \cdot (\sqrt{2} - 1) + 1 \right] 
\end{align}
where $\mathbbm{1}(\cdot)$is a parity indicator function that is 0 at even numbers and 1 at odd numbers.
Consequently, we derive a revised quantization scaling factor:
$\boldsymbol{s}' = 1 \cdot \left[ \mathbbm{1}(\mathbf{A}_q)\cdot(\sqrt{2}-1)+1 \right]$.
This design preserves numerical precision while offering better compatibility with hardware-efficient implementations.
Accordingly, the attention--value matrix multiplication can be executed efficiently using bit-shift operations:
\begin{equation}
    \mathbf{A}\cdot \mathbf{V}_q = \left(\mathbf{V}_q \gg \left\lfloor \frac{\mathbf{A}_q}{2} \right\rfloor \right) \cdot \boldsymbol{s}'
\end{equation}
where $\gg$ denotes right bit-shift and the scaling factor $\boldsymbol{s}'$ will be fused into $\mathbf{V}_q$'s quantization parameters.

\subsubsection{Sensitivity-Guided Mixed-Precision Expert Quantization}
\label{subsec:mixed_prec}
\label{subsec:hybrid_quant}
\begin{figure}[t]
  \centering
  \subfloat[Empirically measured accuracy sensitivity to expert quantization.\label{fig:expert_accuracy}]{
    \includegraphics[width=0.45\textwidth]{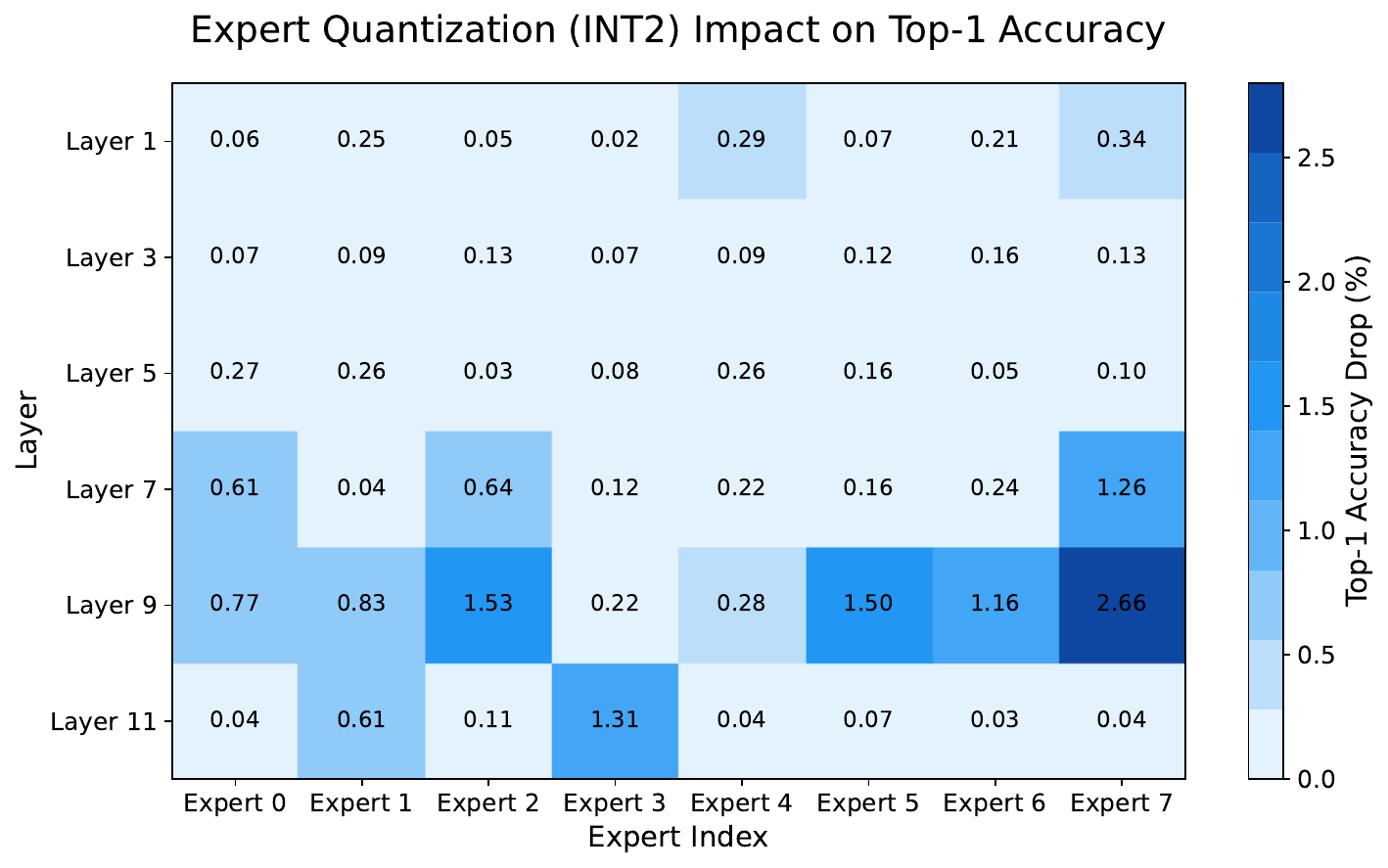}
  }\hfill
  \subfloat[Gradient-based expert accuracy sensitivity heatmap.\label{fig:grad_sensitivity}]{
    \includegraphics[width=0.45\linewidth]{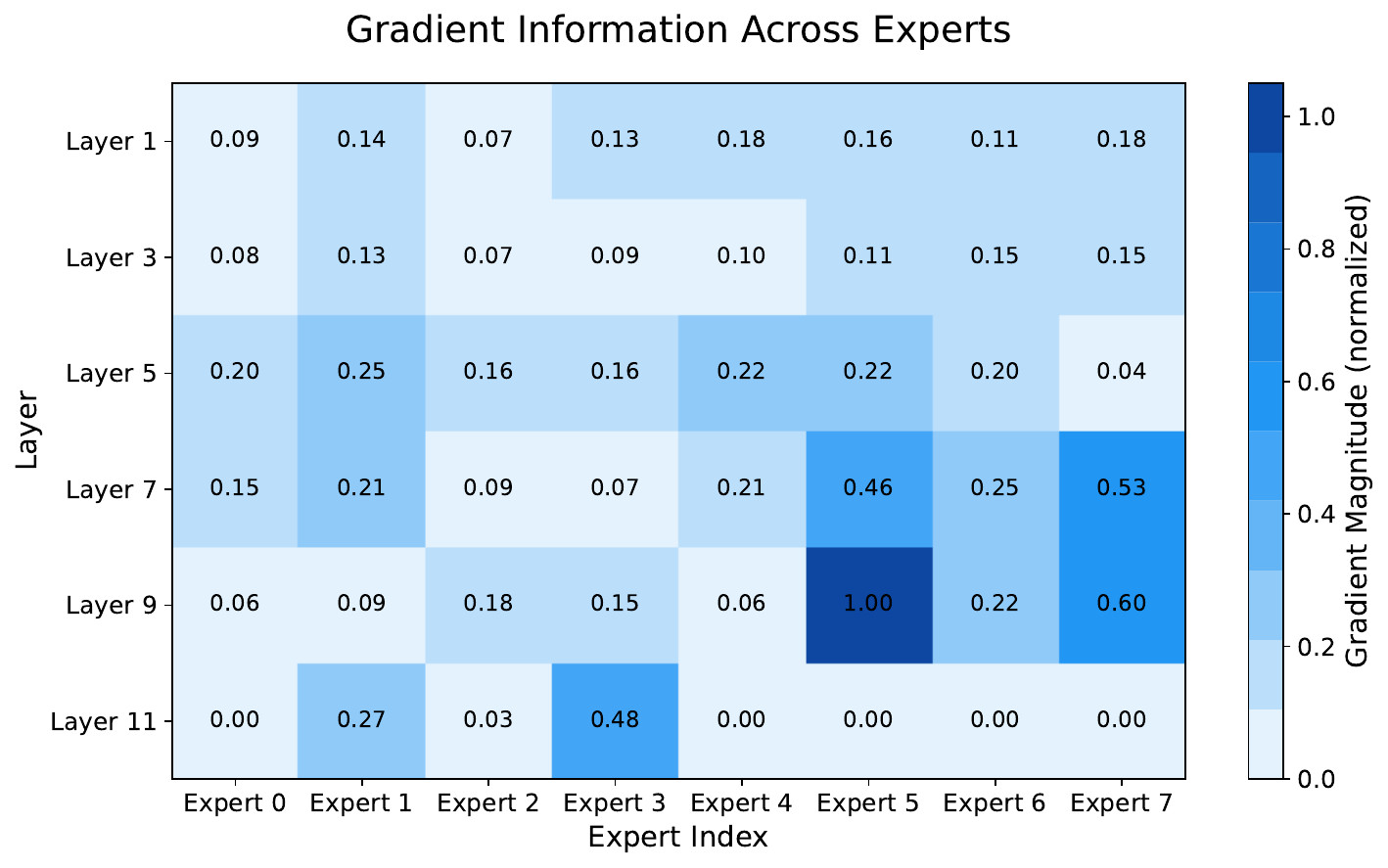}
  }
\caption{Expert-wise quantization sensitivity in V-MoE-B, contrasting empirical accuracy degradation and gradient-based sensitivity prediction. Rows and columns correspond to MoE layers and expert indices, respectively. The left heatmap reports the Top-1 accuracy drop (\%) when quantizing a single expert to 2-bit, whereas the right heatmap shows the normalized sensitivity scores used for expert ranking in mixed-precision quantization.}
  \label{fig:accuracy_heatmap}
\end{figure}
While reparameterization-based quantization provides a unified and efficient solution for dense ViT/DeiT backbones, MoE-ViTs introduce an additional degree of freedom: experts are sparsely activated and can exhibit highly heterogeneous robustness to low-bit quantization. Fig.~\ref{fig:expert_accuracy} confirms this heterogeneity in V-MoE-B by showing the empirically measured Top-1 accuracy drop when quantizing one expert to 2-bit at a time, where the degradation varies substantially across layers and experts. Such non-uniformity indicates that uniform bit-widths are suboptimal, and motivates an expert-aware mixed-precision strategy that ranks experts by quantization sensitivity and assigns bit-widths accordingly, thereby bridging model characteristics with deployment constraints (bit-width/traffic) under the same inference pipeline. 

Prior MoE deployments often rely on routing frequency, as it largely dictates off-chip expert reloads and hence performance. In our ECS setting, this signal becomes much less predictive when used alone because weights are amortized over expert-batched token groups, making routing frequency no longer a direct proxy for loading cost. A natural first attempt is to use gradient-only sensitivity (Fig.~\ref{fig:grad_sensitivity}), which captures the coarse-grained trend but does not consistently match the measured loss ordering in Fig.~\ref{fig:expert_accuracy}. Therefore, we construct a hybrid sensitivity metric that combines routing and gradient information to improve rank consistency for mixed-precision allocation.

To guide mixed-precision allocation among experts in the MoE layers, let $g_{l,e}$ denote the magnitude of the weight gradient of expert $e$ in layer $l$, and let $r_{l,e}$ denote its routing score. We consider the softmax-normalized routing probability $p_{l,e} = \mathrm{softmax}(z_{l,e})$ instead of the raw logits $z_{l,e}$, as it directly reflects how frequently and confidently the router selects each expert. The hybrid sensitivity of expert $(l,e)$ is then defined as:
\begin{equation}\label{eq:hybrid_para}
    s_{l,e}(\alpha) = \xi \cdot \alpha \, \tilde{p}_{l,e} + (1-\alpha)\, \tilde{g}_{l,e}, \quad \alpha \in [0,1],\ \xi\in\{+1,-1\},
\end{equation}

where $\tilde{p}_{l,e}$ and $\tilde{g}_{l,e}$ denote appropriately normalized routing and gradient statistics, respectively, and $\xi$ captures the correlation direction between routing statistics and quantization sensitivity. 

Notably, in autoregressive MoE-LLMs, a common heuristic is that expert usage frequency is positively correlated with the required numerical precision: hot experts that are frequently routed tend to dominate the overall model behavior and are thus typically assigned higher precision, whereas cold experts that are rarely activated are often quantized more aggressively. However, this frequency--precision heuristic does not directly carry over to vision MoE, where the routing-sensitivity relationship is not necessarily monotonic. In practice, a high-frequency expert may also be less sensitive due to stronger specialization, more stable weight/activation statistics, or richer training exposure, while rarely activated experts can also be fragile under aggressive quantization.

Therefore, we introduce $\xi\in\{+1,-1\}$ to flexibly accommodate either positive or negative correlation when incorporating routing cues for precision allocation. 
Since the downstream decision is a Top-$K$ selection, the sensitivity score does not need to match the exact accuracy loss, but should preserve the relative ordering among experts. 
We further adopt weights $\alpha$ and $1-\alpha$ to balance routing and gradient cues.

We treat $s_{l,e}(\alpha)$ as a practical surrogate for expert-wise quantization sensitivity, and calibrate its hyperparameters using a small held-out calibration set. To avoid exhaustive per-expert evaluation, we perform calibration on a small subset of experts and use the resulting setting to rank all experts for mixed-precision assignment. Specifically, we first determine the sign $\xi\in\{+1,-1\}$ by checking whether the routing statistic $\tilde{p}_{l,e}$ is positively or negatively correlated with the measured accuracy drop on the sampled experts when individually quantizing expert $(l,e)$ to a low bit-width. We then sweep $\alpha\in[0,1]$ and select $\alpha^*$ to maximize rank consistency between $s_{l,e}(\alpha)$ and the measured expert-wise accuracy degradation, since the downstream decision only requires a Top-$K$ selection. In implementation, we adopt correlation-based criteria (e.g., Spearman rank correlation) to choose $\alpha^*$, while detailed correlation curves and the selected hyperparameters are deferred to Section~\ref{subsec:exp_hybrid_metric}.

Given the hybrid sensitivity scores $\{s_{l,e}(\alpha^*)\}$, we next design a Top-$K$ selection scheme to identify the most accuracy-critical experts for high-precision quantization. A key challenge is that different MoE layers may exhibit very different scales of routing scores and gradient magnitudes, making raw sensitivities across layers not directly comparable. To mitigate this, we apply layer-wise normalization to obtain
\begin{equation} \label{eq:hybrid_sensitivity}
    \hat{s}_{l,e} = \frac{s_{l,e}(\alpha^*) - \mu_l}{\sigma_l},
\end{equation}
where $\mu_l$ and $\sigma_l$ are the mean and standard deviation of $\{s_{l,e}(\alpha^*)\}_e$ within layer $l$. Alternatively, a min--max normalization within each layer can be employed with a similar effect.

After normalization, we flatten all experts across all layers and rank them globally according to $\hat{s}_{l,e}$ in descending order. Given a global budget of $K$ high-precision experts out of $M$ total experts, we select the Top-$K$ experts in this global ranking for high bit-width quantization, while quantizing the remaining $M-K$ experts to a lower bit-width. In practice, we further enforce a mild per-layer constraint that each MoE layer retains at least one high-precision expert, which prevents degenerate cases where all experts in a particularly sensitive layer might be quantized to low precision. This layer-wise normalization, followed by global ranking, allows us to allocate the high-precision budget to the truly most sensitive experts across the entire network, rather than distributing it uniformly or independently per layer.

We adopt a mixed-precision design that keeps the standard feed-forward (FFN) layers in 8-bit fixed point, while aggressively compressing the MoE experts with heterogeneous bit-widths. Concretely, we partition the experts into a high-precision subset and a low-precision subset according to the proposed Top-$K$ selection. Let $b_{\text{hi}}$ and $b_{\text{lo}}$ denote the bit-widths for the high-precision and low-precision experts, respectively, and let $\rho \in (0,1]$ denote the fraction of experts assigned to high precision. The average bit-width of expert weights is then
\begin{equation}
    \bar{b} = \rho\, b_{\text{hi}} + (1-\rho)\, b_{\text{lo}}.
\end{equation}

In our design, we set $b_{\text{lo}}=2$ bits to maximize compression for low-sensitivity experts, and consider $b_{\text{hi}} \in \{3,4\}$ bits for the high-sensitivity subset. This provides a simple knob to trade accuracy for storage and bandwidth: choosing $b_{\text{hi}}=4$ typically yields a more favorable accuracy-efficiency balance, while $b_{\text{hi}}=3$ offers a more aggressive compression point at the cost of larger accuracy degradation. We evaluate these configurations under different $\rho$ values and report the resulting accuracy and efficiency trade-offs in Section~\ref{subsec:exp_hybrid_metric}. Based on this study, we use the $(4,2)$ mixed-precision setting as the default configuration, and treat $(3,2)$ as an optional extreme-compression operating point for highly resource-constrained scenarios.

\subsubsection{Bit-Width-Aware Dynamic Top-1 Routing}
\label{subsec:dynamic_top1}
Building on the queue-based Top-2 dispatch introduced in Section~\ref{subsec:exec_model}, we now specify a lightweight \emph{bit-width-aware} switching rule to translate sensitivity-guided mixed precision (Section~\ref{subsec:mixed_prec}) into a practical accuracy-latency trade-off. Our runtime only requires a confidence comparison and a lookup of the bit-width metadata of the selected experts; this information is readily available in the dispatch pipeline and is efficiently supported by the accelerator realization (Section~\ref{sec:hw_arch}). In practice, let $p_1 \ge p_2$ denote the Top-2 softmax routing probabilities for a token, and let $e_1, e_2$ be the corresponding experts. We define a bounded confidence score
\begin{equation}
\gamma = \frac{p_1}{p_1+p_2} \in [0.5,1).
\end{equation}

Since experts are quantized into only two bit-width levels (high and low), we use a lightweight bit-width-aware threshold that depends only on the relative precision between the Top-1 and Top-2 experts. Let $b_e \in \{b_{\text{hi}}, b_{\text{lo}}\}$ denote the bit-width of expert $e$. Starting from a base threshold $\tau_0$, we define
\begin{equation}
\tau(e_1,e_2) = \tau_0 \cdot \kappa\!\big(\mathrm{cmp}(b_{e_2}, b_{e_1})\big),
\end{equation}
where $\mathrm{cmp}(b_{e_2}, b_{e_1}) \in \{>,=,<\}$ indicates whether the secondary expert $e_2$ has a higher, equal, or lower bit-width than the primary expert $e_1$. Intuitively, skipping $e_2$ is more risky when it has higher precision, and is relatively safer when it has lower precision; therefore, we impose the monotonic constraint
\begin{equation}
\kappa(>) \ge \kappa(=) \ge \kappa(<),
\end{equation}
so that the switching policy becomes more conservative when $b_{e_2} > b_{e_1}$ and more aggressive when $b_{e_2} < b_{e_1}$. The constants $\tau_0$ and $\kappa(\cdot)$ are pre-calibrated for each mixed-precision configuration and constrained to satisfy $\tau(e_1,e_2)\in[0.5,1)$, thus no runtime clipping is required.

We then execute Top-1 if $\gamma > \tau(e_1,e_2)$, and otherwise fall back to Top-2:
\begin{equation}
y =
\begin{cases}
p_1 f_{e_1}(x), & \text{if } \frac{p_1}{p_1+p_2} > \tau(e_1,e_2), \\
p_1 f_{e_1}(x) + p_2 f_{e_2}(x), & \text{otherwise}.
\end{cases}
\end{equation}
Importantly, when Top-1 is selected, we keep the original gate value $p_1$ and do \emph{not} redistribute the probability mass (e.g., replacing $p_1$ with $p_1+p_2$), so that the routing semantics remain consistent with the original model. We evaluate the resulting accuracy-efficiency trade-off in Section~\ref{subsec:exp_top1_routing}.

\section{Accelerator Architecture}
\label{sec:hw_arch}

Building upon the Expert-Centric Scheduling method introduced in Section~\ref{subsec:exec_model}, we present an FPGA accelerator architecture that realizes the required kernel organization under practical resource and bandwidth constraints. 
Under realistic FPGA limits, the attainable batching granularity and expert residency are jointly constrained by on-chip memory capacity/bandwidth (e.g., BRAM/URAM), available DSP resources, and interconnect throughput, while attention further imposes sequence-level synchronization barriers. 
These constraints call for an architecture that balances on-chip reuse and off-chip streaming and mitigates pipeline bubbles caused by mismatched operator behaviors. 
Accordingly, we describe the overall accelerator organization and the attention/linear kernel realization that together enable efficient MoE-ViT inference.

\subsection{Accelerator Overview}
\label{subsec:overall_arch}
\begin{figure}[t]
\centering
\includegraphics[width=.85\textwidth]{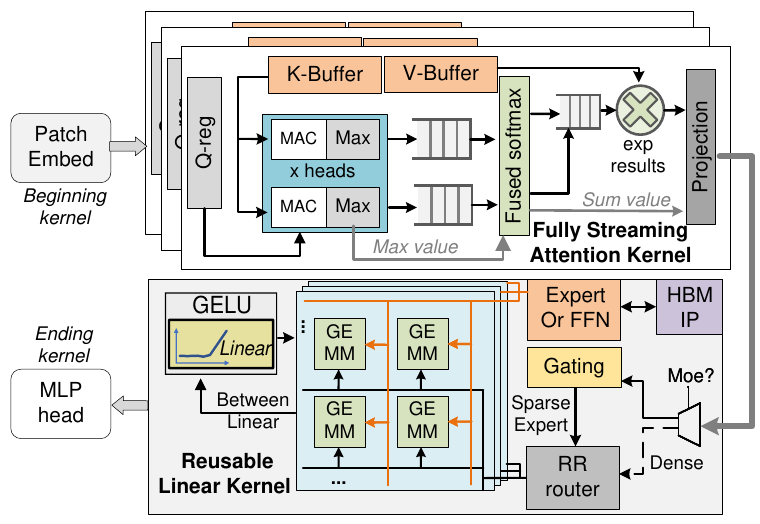}
\caption{The overall architecture of \placeh.} \label{fig:overall2}
\end{figure}
As shown in Fig.~\ref{fig:overall2}, the architecture of \placeh\ is tailored to the Expert-Centric Scheduling model described in Section~\ref{subsec:exec_model}. 
Concretely, the model is partitioned into a multi-head self-attention (MSA) kernel and a reusable linear kernel shared by dense FFNs and MoE experts. Activations are tiled along the token and channel dimensions and processed in a streaming fashion. 
While the router determines the target experts for each token, the hardware organizes execution by grouping tokens destined for the same expert into batches, enabling expert weights to be loaded once and reused across multiple tokens. This organization directly reflects our Expert-Centric Scheduling principle and avoids fine-grained per-token scheduling in hardware.

Moreover, since each transformer layer comprises an MSA sub-layer followed by an MoE (or dense FFN) sub-layer, we employ a double-buffered producer-consumer schedule to overlap the two stages. Specifically, while the streaming MSA kernel continuously produces activation tiles into one buffer, the router and reusable linear kernel concurrently consume tiles from the other buffer to perform expert-wise batch execution. The two buffers are swapped with lightweight synchronization, forming a pipelined execution across the sub-layers; after pipeline warm-up, the per-layer latency is largely determined by the slower stage rather than the sum of both stages.

Host-device communication occurs only at the beginning and end of inference. The host transfers input images and model parameters to device memory before execution starts; once the entire forward pass completes, results are transferred back to host memory. During inference, the host only orchestrates kernel launches and buffer swaps, while intermediate activations remain on-chip or in high-bandwidth memory, avoiding frequent host-device interactions.

\begin{figure}[t]
  \centering
    \centering
    \subfloat[]{
      \includegraphics[width=0.25\linewidth]{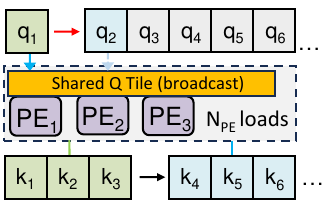}
    }
    \subfloat[]{
      \includegraphics[width=0.25\linewidth]{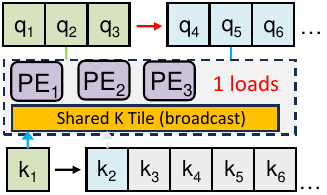}
    }
    \subfloat[]{
    \includegraphics[width = 0.32\linewidth]{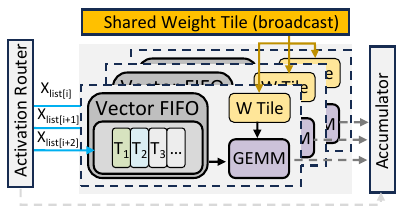}
    }
\caption{Dataflow reordering for bandwidth-efficient MoE-ViT execution. 
(a) Conventional $QK^{\top}$ scheduling that broadcasts a shared $\mathbf{Q}$ tile across PEs while streaming $\mathbf{K}$ tiles. 
(b) Reorder-based $QK^{\top}$ scheduling that instead broadcasts a shared $\mathbf{K}$ tile and assigns distinct $\mathbf{Q}$ tiles to PEs, reducing activation loads from $N_{\mathrm{PE}}$ to 1 per step. 
(c) Tile-level reordering in the unified linear kernel using an activation router and vector FIFO with broadcast weight tiles for improved reuse.}

  \label{fig:reorder}
\end{figure}

\subsection{Dataflow for Attention and Experts}
\label{subsec:dataflow}

For large-scale MoE-ViTs, the combined footprint of backbone and expert parameters inevitably exceeds the available on-chip storage. 
Naïvely streaming all weights and activations from off-chip memory can therefore saturate memory bandwidth and severely limit scalability. 
To address this challenge, we refine the internal dataflow of both attention and linear/MoE computation so that off-chip traffic is organized in a bandwidth-aware manner and largely decoupled from the degree of parallelism, even when only a subset of parameters can reside on chip at any time.

\textbf{Attention dataflow.}
On the attention side, we adopt a coarse-grained patch reordering strategy, as illustrated in Fig.~\ref{fig:reorder}. 
Instead of performing $QK^{\top}$ in a naïve blockwise fashion that repeatedly reloads key/value tiles, input tokens are partitioned into patches and reordered such that each key/value tile is reused by multiple query tiles before eviction from on-chip buffers. 
This transformation significantly reduces redundant activation loading and balances the workload across attention processing elements.

Rather than treating softmax as an indivisible operator, we decouple its computation into the evaluation of unnormalized attention scores (numerator) and the corresponding normalization factor (denominator). 
Under the reordered attention dataflow, the numerator can be accumulated and quantized on the fly during the streaming $QK^{\top}$ computation, while the denominator is derived as a lightweight reduction over the same statistics without materializing full-precision intermediate results. 
This separation allows softmax normalization to be naturally fused into the subsequent $PV$ computation, forming a fully streaming attention pipeline that is both bandwidth-efficient and compatible with the reparameterization-based post-softmax quantization introduced in Section~\ref{subsec:post_softmax_quant}.

\textbf{Linear and expert dataflow.}
For linear layers, including both dense FFNs and MoE experts, we employ a unified linear kernel shared across all linear operations. 
Rather than instantiating separate compute engines for different layers or experts—which would fragment resources and reduce utilization—we deploy a fixed number $N_{\text{L}}$ of linear compute units (CUs) and reuse them across both dense and sparse execution modes. 
Activations are tiled and distributed to CUs via an on-chip router, while weight tiles are prefetched and cached following the execution pattern.

Concretely, tokens routed to the same expert are grouped into compact dispatch queues, and each expert is executed in a batched manner to maximize weight reuse. 
When expert parameters cannot be fully resident on chip, weights are prefetched and loaded at expert granularity, amortizing off-chip transfers across all routed tokens. 
This unified design improves CU utilization, supports runtime reconfiguration between dense and sparse modes, and alleviates external memory bandwidth pressure by exploiting the temporal locality of weight references.

Importantly, the unified linear kernel and parallel-based dataflow naturally accommodate a confidence-aware dynamic Top-1/Top-2 routing policy without disrupting expert-batched execution. The formulation and calibration of this routing strategy are described in Section~\ref{subsec:dynamic_top1}.

\section{Experiments} \label{sec:experiments}
Since few prior FPGA MoE-ViT implementations are publicly available, we complement MoE-ViT results with dense ViT/DeiT quantization baselines for broader comparison.

\subsection{Experimental Setup}
\begin{table}[tb]
\centering
\setlength{\tabcolsep}{3.5pt}
\renewcommand{\arraystretch}{1.05}
\caption{Model Configurations and Checkpoint Availability Used in This Work. For MoE variants, the additional gating parameters (feature\_dim $\times$ num\_experts) contribute negligibly to the total parameter count. Rows marked with \textsuperscript{*} are used only for hardware evaluation because the released checkpoints do not include complete MLP/expert weights required for end-to-end accuracy reproduction.}
\label{tab:model_variants}
\setlength{\tabcolsep}{7pt}
\resizebox{\columnwidth}{!}{
\begin{tabular}{lccccccc}
\toprule
\textbf{Model} & \textbf{Image Size} & \textbf{Dim} & \textbf{Heads} & \textbf{Layers} & \textbf{\#Experts} & \textbf{MoE Placement} & \textbf{Usage} \\
\midrule
DeiT/ViT-B        & $224^2$ & 768 & 12 & 12 & -- & Dense & Acc.\,+\,HW \\
DeiT/ViT-S        & $224^2$ & 384 & 6  & 12 & -- & Dense & Acc.\,+\,HW \\
DeiT/ViT-T        & $224^2$ & 192 & 3  & 12 & -- & Dense & Acc.\,+\,HW \\
\midrule
V-MoE-B           & $224^2$  & 768 & 12 & 12 & 8 & every other layer & Acc.\,+\,HW \\
V-MoE-S\textsuperscript{*}  & $224^2$  & 384 & 6  & 12 & 8 & Last two MoE layers & HW only \\
V-MoE-T\textsuperscript{*} & $256\times128$  & 192 & 3  & 12 & 8 & every other layer & HW only \\
\bottomrule
\end{tabular}}
\end{table}

\subsubsection*{Quantization Evaluation}
We evaluate post-training quantization on ImageNet~\cite{deng2009imagenet} following a unified setup for both dense ViTs/DeiTs and MoE-ViTs, as shown in Table~\ref {tab:model_variants}. We first quantize standard ViT/DeiT backbones using reparameterization-based quantization, and report the resulting accuracy on the ImageNet validation set. For quantization calibration, we randomly sample 32 images from the ImageNet training set to estimate activation distributions and compute offline scaling factors for both activations and weights~\cite{lin2022fqvit, liu2021post, xiao2023smoothquant}.

For MoE-ViT, we perform expert-wise sensitivity analysis on publicly available V-MoE checkpoints and use the derived sensitivity parameters to guide mixed-precision quantization across experts. Unfortunately, existing V-MoE accelerator-oriented checkpoints are not fully open-sourced (e.g., missing complete MLP/expert weights), and the released models differ across variants. Therefore, we use the fully reproducible checkpoints for accuracy/quantization evaluation and the partially released ones only for hardware-centric benchmarking. We compare different routing/statistics-driven variants, and finally incorporate Top-1 routing to obtain a practical accuracy--latency trade-off, which is analyzed in the subsequent sections.

\subsubsection*{Hardware Deployment and Platform Selection} 
We deploy MoE-ViT on the Xilinx ZCU102 and Alveo U280 platforms using Vitis HLS and Vivado (v2022.2). Since V-MoE~\cite{riquelme2021scaling} lacks a PyTorch implementation, we adopt $\text{M}^3$ViT~\cite{fan2022m3vit}, which shares the same computation but differs in execution order. We use PyTorch (v2.0.1) with a batch size of 4. 

The ZCU102 features a single-SLR architecture with limited resources (2520 DSPs, 1824 BRAMs, 21 GB/s DDR bandwidth). In contrast, the U280 provides a multi-SLR architecture with significantly more resources (9024 DSPs, 2160 BRAMs distributed across 3 SLRs) and high memory bandwidth (460 GB/s) via 8 GB of HBM2. In our evaluation, latency specifically denotes the actual kernel execution time, defined as the interval between enqueueing the kernel command and receiving the completion signal.

\subsection{Quantization Algorithm Validation}
\begin{table}[tbp]
\centering
\caption{Quantization results of image classification on ImageNet, where each entry reports Top-1 accuracy (\%). ``W/A/Attn'' indicates the quantization bit-width of weights, activations, and attention maps, respectively.}
\resizebox{\linewidth}{!}{
\begin{threeparttable}{
\begin{tabular}{l|c|c|c|c|c|c|c|c|c}
\toprule
\textbf{Method} & \textbf{W/A/Attn} & \textbf{HW-friendly} & \textbf{VMoE-B} & \textbf{ViT-T} & \textbf{ViT-S} & \textbf{ViT-B} & \textbf{DeiT-T} & \textbf{DeiT-S} & \textbf{DeiT-B} \\ \midrule
\textbf{Full Precision} & 32/32/32& \frownie & 85.17 & 75.46 & 81.39 & 84.53 & 72.21 & 79.85 & 81.85 \\ 
\textbf{MinMax\cite{lin2022fqvit}} & 8/8/8& \smiley & 82.54 & 19.87 & 30.28 & 23.64 & 70.94 & 75.05 & 78.02 \\
\textbf{RePQ-ViT\cite{li2023repq}}$^*$ & 8/8/8& \smiley & - & 72.85 & 81.31 & 84.36 & 71.94 & 79.76 & 81.79 \\
\textbf{TSPTQ-ViT\cite{tai2023tsptq}} & 8/8/8 & \smiley & - & - & 81.20 & 84.11 & 71.87 & 79.56 & 81.72 \\ 
\textbf{FQ-ViT\cite{lin2022fqvit}} & 8/8/4 &\smiley \smiley& - & - & - & 82.68 & 71.07 & 78.40 & 80.85 \\ 
\textbf{P2-ViT\cite{shi2024p}} & 8/8/4 & \smiley \smiley& - & - & - & 82.80 & 70.92 & 78.24 & 80.96 \\ \midrule
\rowcolor[gray]{0.95}
\textbf{Our Method} & 8/8/4 & \smiley \smiley & \textbf{84.89} & \textbf{71.79} & \textbf{80.12} & \textbf{83.99} & \textbf{71.64} & \textbf{79.38} & \textbf{81.60} \\
\bottomrule
\end{tabular}}
\captionsetup{justification=raggedright,singlelinecheck=false}
\caption*{\footnotesize $^*$ Reproduced from open-source code.}
\end{threeparttable}}
\label{table:quantization}
\vspace{-0.4cm}
\end{table}

To validate the effectiveness of the proposed reparameterized quantization method in preserving model accuracy, we conducted experiments on the ImageNet dataset using various architectures, including ViT \cite{dosovitskiy2020image} and DeiT \cite{deit}, and compared the results with previous works\cite{li2023repq, tai2023tsptq, lin2022fqvit, shi2024p}. 

As summarized in Table~\ref{table:quantization}, our approach achieves hardware-compatible quantization while maintaining minimal accuracy degradation. Notably, the method delivers 83.99\% top-1 accuracy under an 8/8/4-bit configuration on ViT-B. In addition, the accuracy loss of our quantization scheme on V-MoE is also presented in Table~\ref{table:quantization}, showing only a 0.28\% reduction compared to full precision.

Surprisingly, we observe that quantizing all expert weights in V-MoE from 8-bit to 4-bit introduces negligible accuracy change under our hardware-compatible quantization setup. We attribute this behavior to the intrinsic robustness of MoE-FFN experts to moderate weight perturbations, where residual connections and normalization mitigate small deviations in expert outputs.

\subsection{Ablation on Hybrid Expert Sensitivity Metric}
\label{subsec:exp_hybrid_metric}
\begin{figure*}[t]
  \centering
  \subfloat[Pearson correlation between $s_{l,e}(\alpha)$ and the measured accuracy drop.
  \label{fig:alpha_correlation_pearson}]{
    \includegraphics[width=0.48\linewidth]{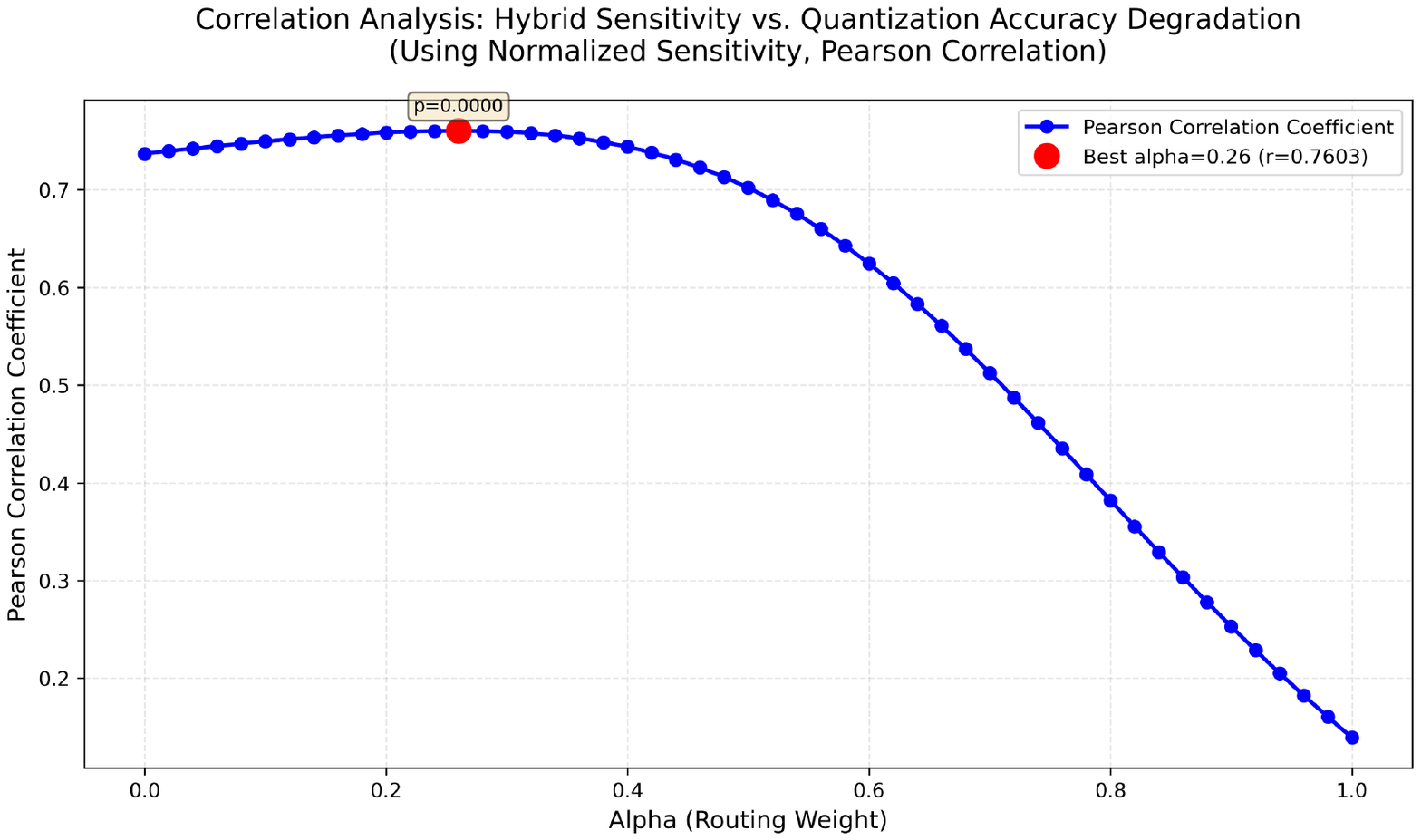}
  }\hfill
  \subfloat[Spearman rank correlation between $s_{l,e}(\alpha)$ and the measured accuracy drop.
  \label{fig:alpha_correlation_spearman}]{
    \includegraphics[width=0.48\linewidth]{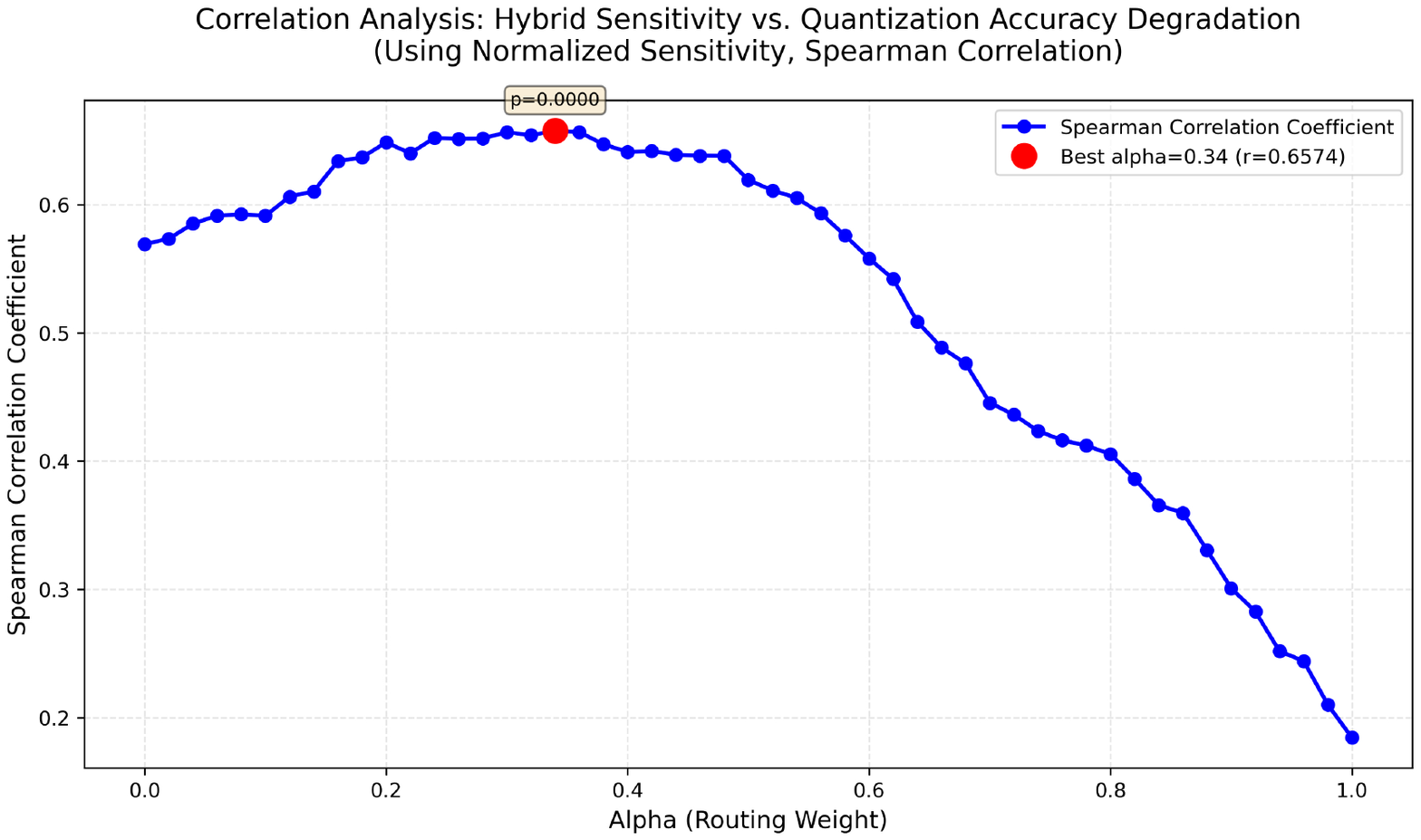}
  }

  \vspace{0.5em}

  \subfloat[Five randomly generated mixed-precision trials and their mean.
  \label{fig:random_decent}]{
    \includegraphics[width=0.48\linewidth]{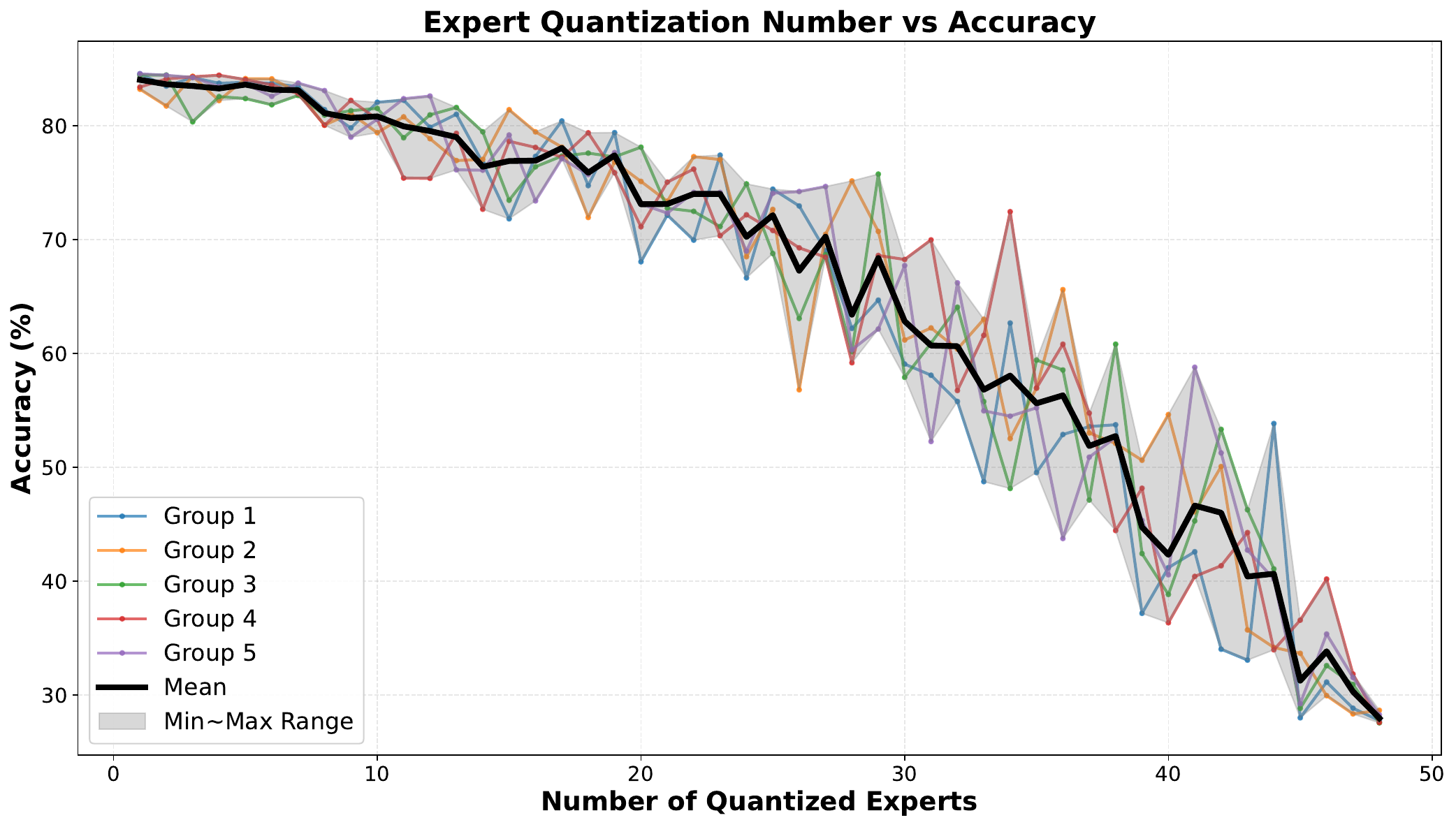}
  }\hfill
  \subfloat[Comparison between the random-trial mean and the sensitivity-based predicted accuracy degradation.
  \label{fig:sensitive_decent}]{
    \includegraphics[width=0.48\linewidth]{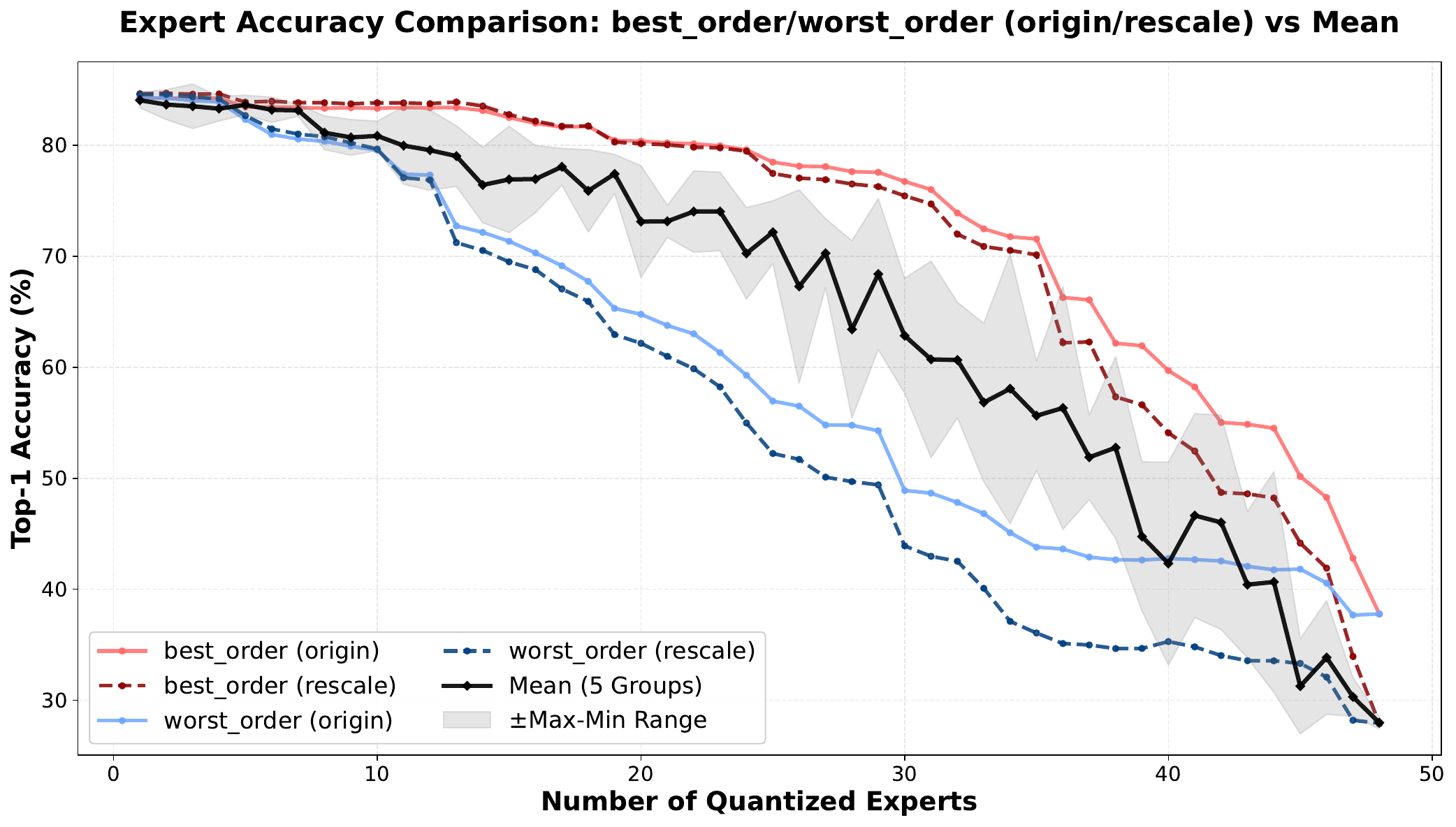}
  }

  \caption{Effectiveness of the proposed hybrid sensitivity metric for expert-wise mixed-precision quantization.
  (a)--(b) Correlation between the hybrid sensitivity $s_{l,e}(\alpha)$ and the measured expert-wise accuracy degradation under low-bit quantization, evaluated using Pearson and Spearman metrics.
  (c)--(d) Measured accuracy degradation under different numbers of quantized experts, comparing random mixed-precision baselines with sensitivity-based expert ordering.}
  \label{fig:hybrid_sensitivity_ablation}
\end{figure*}
In this subsection, we validate the proposed hybrid expert sensitivity metric from two aspects:
(1) whether it can accurately identify accuracy-critical experts, and
(2) whether the resulting sensitivity-guided mixed-precision allocation leads to a favorable accuracy--efficiency trade-off.

\subsubsection{ Correlation with measured expert sensitivity.}
We first evaluate whether the proposed metric can identify experts that are more sensitive to low-bit quantization.
For each expert $(l,e)$, we individually quantize its weights to 2-bit while keeping all other experts at 4-bit, and use the resulting accuracy degradation as the ground-truth sensitivity.
We then compute the proxy sensitivity $s_{l,e}(\alpha)$ in~\eqref{eq:hybrid_para} over $\alpha \in [0,1]$, using either softmax-normalized routing probabilities or raw routing logits, and measure its Pearson and Spearman correlations with the observed accuracy drop.

In practice, we calibrate $\xi$ and $\alpha$ on a small held-out set using a small subset of experts. Specifically, $\xi$ is determined by the sign of the correlation between routing statistics and the measured accuracy drop, while $\alpha$ is chosen to maximize the rank consistency with the measured expert-wise sensitivity. Fig.~\ref{fig:alpha_correlation_pearson} and Fig.~\ref{fig:alpha_correlation_spearman} show the correlation results. With softmax probabilities, the hybrid metric reaches the highest Pearson correlation of $r_{\mathrm{P}} \approx 0.7603$ at $\alpha = 0.26$, and the highest Spearman correlation of $r_{\mathrm{S}} \approx 0.6574$ at $\alpha = 0.34$, both outperforming the gradient-only ($\alpha = 0$) and routing-only ($\alpha = 1$) baselines.

Since expert allocation is ultimately a rank-based Top-$K$ selection problem, Spearman correlation is more relevant to downstream mixed-precision assignment.
Therefore, we adopt softmax-normalized routing probabilities and set $\alpha=\alpha^*$ to the value that maximizes the Spearman correlation in the following experiments.

\subsubsection{  Mixed-precision configurations guided by the proposed metric.}
We next study whether the proposed sensitivity metric leads to effective mixed-precision expert allocation.
All dense FFN layers are quantized to 8-bit, while only the expert bit-widths are varied.
Let $b_{\mathrm{hi}}$ and $b_{\mathrm{lo}}$ denote the bit-widths of high- and low-sensitivity experts, and let $\rho$ denote the fraction of experts assigned to high precision.
The resulting average expert bit-width is $\bar{b} = \rho b_{\mathrm{hi}} + (1-\rho) b_{\mathrm{lo}}$.

Table~\ref{tab:mixed_precision} summarizes representative configurations selected according to the proposed metric.
The uniform 4-bit baseline achieves $84.69\%$ accuracy.
Using sensitivity-based Top-$K$ selection with $(b_{\mathrm{hi}}, b_{\mathrm{lo}})=(4,2)$ and $\rho=0.25$, the model achieves $82.91\%$ accuracy, with only $2.14$ percentage points degradation while reducing the average expert bit-width to $\bar{b}=3.5$ bits, corresponding to a $12.5\%$ reduction relative to the 4-bit baseline.
This configuration offers a favorable accuracy--efficiency trade-off and is therefore adopted as the default mixed-precision setting.

For more aggressive compression, we further consider $(b_{\mathrm{hi}}, b_{\mathrm{lo}})=(3,2)$ with the same $\rho=0.25$.
This reduces the average bit-width to $\bar{b}=2.75$ bits, but the accuracy drops to $79.99\%$, corresponding to a total degradation of about $4.70$ percentage points.
Hence, this setting represents a more extreme compression point that may be useful under strict resource constraints, but is less suitable as the default choice.

\begin{figure*}[tb]
  \centering
  \subfloat[$\rho$=0 (Full INT4 baseline)\label{fig:thr_full}]{
    \includegraphics[width=0.32\linewidth]{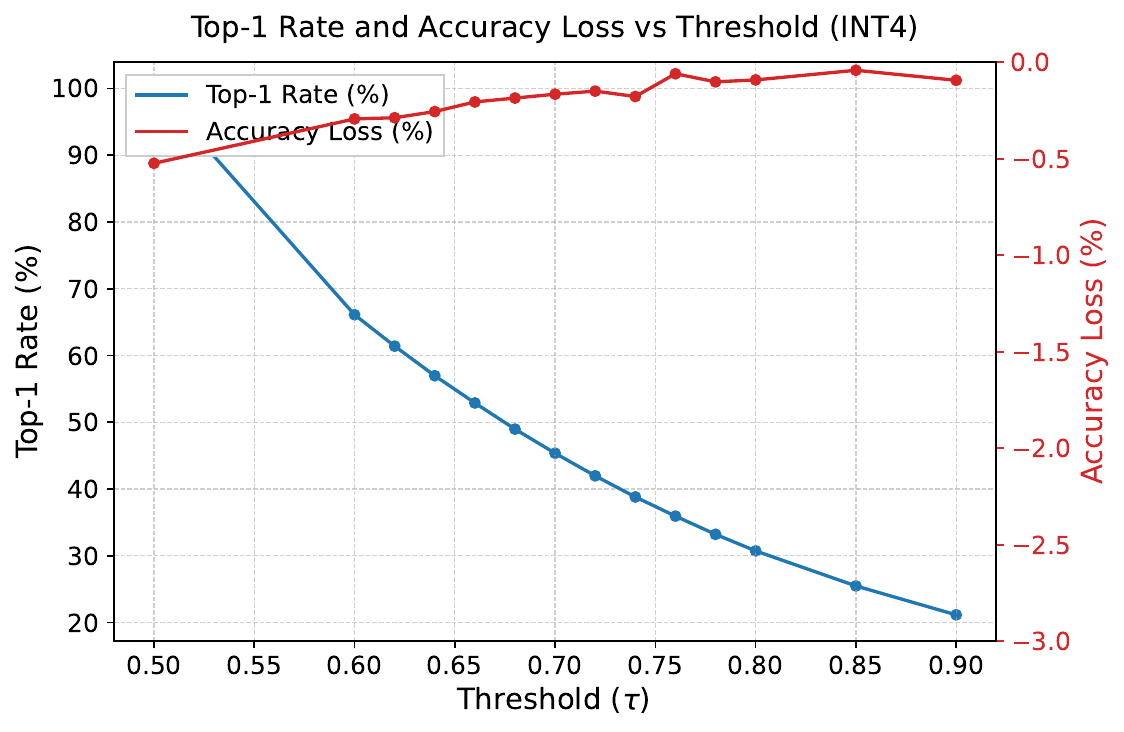}
  }\hfill
  \subfloat[$\rho$=0.25 (Moderate filtering)\label{fig:thr_025}]{
    \includegraphics[width=0.32\linewidth]{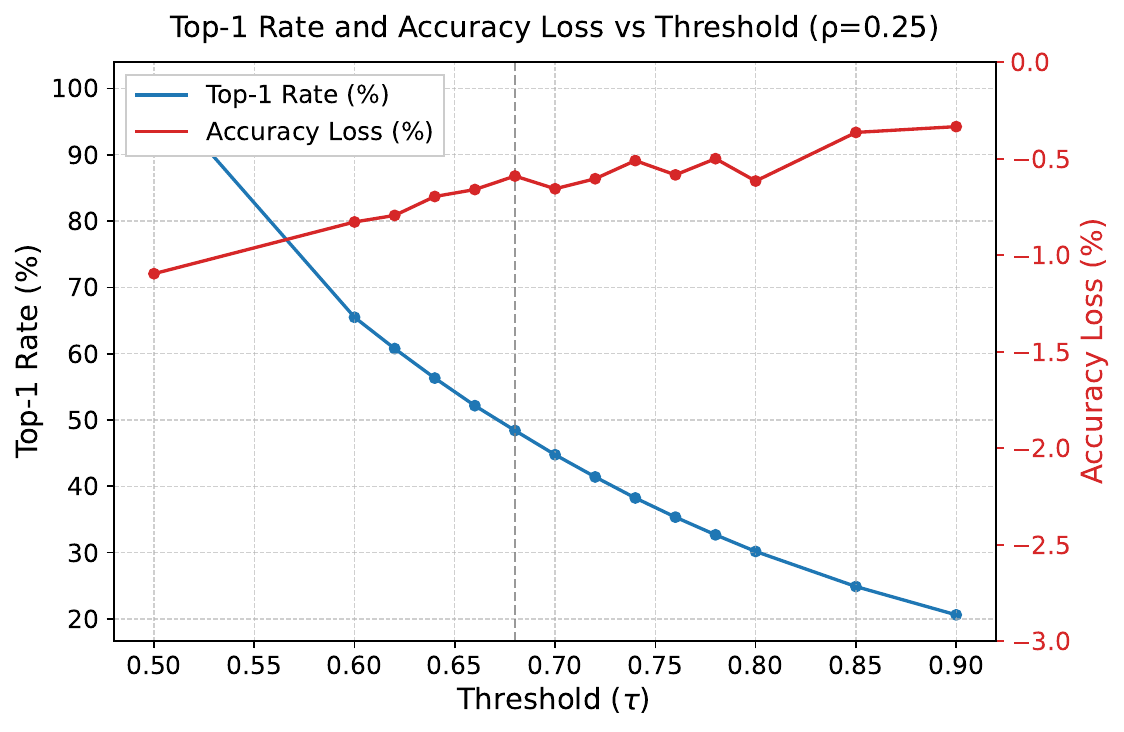}
  }\hfill
  \subfloat[$\rho$=0.625 (Aggressive filtering)\label{fig:thr_0625}]{
    \includegraphics[width=0.32\linewidth]{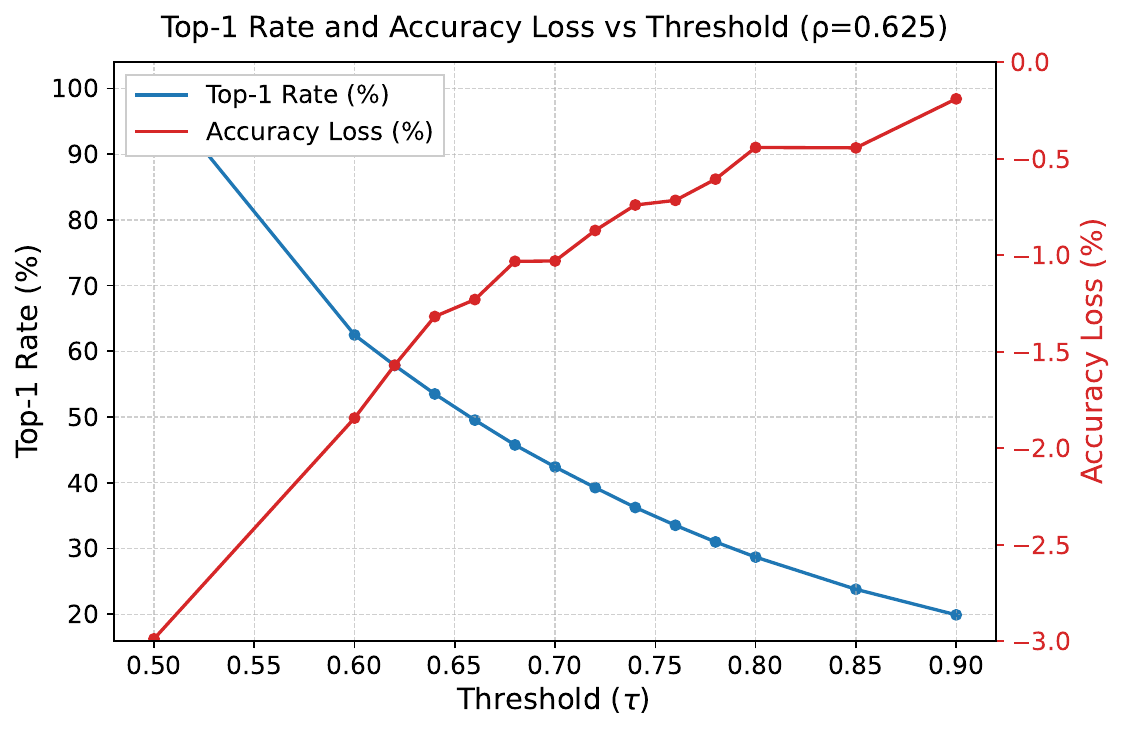}
  }
  \caption{Trade-off between Top-1 rate and accuracy drop vs. routing-confidence threshold in~\placeh~dynamic routing, across three expert-precision settings.}
  \label{fig:threshold_three_cases}
\end{figure*}

\begin{table}[t]
  \centering
  \caption{Ablation on expert-wise mixed-precision configurations. We report
  the average expert bit-width $\bar{b}$, the configuration, the accuracy,
  and the relative bit-width reduction with respect to the 4-bit baseline.}
  \label{tab:mixed_precision}
  \begin{tabular}{l l c c}
    \toprule
    $\bar{b}$ & Configuration & Accuracy (\%) & Bit-width Reduction \\
    \midrule
    4.0   & All INT4 experts                               & 84.69 & $0\%$ \\
    3.0   & All INT3 experts                               & 82.91 & $25\%$ \\
    \rowcolor[gray]{0.95}
    3.5   & Mixed INT4/2 with $p=0.25$ (25\% INT4)         & 83.37 & $12.5\%$ \\
    \rowcolor[rgb]{1.0,0.95,0.95}
    2.75  & Mixed INT4/2 with $p=0.625$ (62.5\% INT4)      & 76.00 & $31.25\%$ \\
    2.75  & Mixed INT3/2 with $p=0.25$ (25\% INT3)         & 79.99 & $31.25\%$ \\
    2.375 & Mixed INT3/2 with $p=0.625$ (62.5\% INT3)      & 75.16 & $40.6\%$ \\
    \bottomrule
  \end{tabular}
\end{table}

\subsection{Effect of Top-1 Expert Routing on Accuracy}
\label{subsec:exp_top1_routing}
\subsubsection*{Threshold selection (INT4 baseline and mixed precision).}
As shown in Fig.~\ref{fig:thr_full}--\ref{fig:thr_0625}, as the effective information in expert outputs diminishes, the accuracy drop becomes increasingly larger under the same threshold $\tau$. Unless otherwise specified, the default hyperparameters are chosen based on the accuracy-efficiency trade-off observed in the calibration study, favoring configurations that preserve accuracy while providing substantial bit-width or workload reduction. Based on this observation, we select $\tau=0.68$ under the $p=0.25$ setting as the baseline configuration for all subsequent experiments.
\begin{table}[t]
\centering
\caption{Effect of bitwidth-aware scaling $\kappa(\cdot)$ at fixed threshold $\tau_0 = 0.68$. Top-1 Rate denotes the proportion of layers that select one expert instead of two. Here, $\kappa_1=\kappa(<)$ and $\kappa_2=\kappa(>)$, corresponding to $b_{e2}<b_{e1}$ and $b_{e2}>b_{e1}$, respectively. }
\label{tab:kappa_effect_cols}
\resizebox{.8\linewidth}{!}{
\begin{tabular}{c | cc cc cc}
\toprule
\multirow{2}{*}{$\kappa_1$} &
\multicolumn{2}{c}{$\kappa_2{=}1.05$} &
\multicolumn{2}{c}{$\kappa_2{=}1.10$} &
\multicolumn{2}{c}{$\kappa_2{=}1.20$} \\
\cmidrule(lr){2-3}\cmidrule(lr){4-5}\cmidrule(lr){6-7}
& Top-1 Rate (\%) & Acc. (\%) & Top-1 Rate (\%) & Acc. (\%) & Top-1 Rate (\%) & Acc. (\%) \\
\midrule
0.95 & 49.39 & 81.61 & 48.92 & 81.55 & 47.98 & 81.58 \\
0.90 & 50.99 & 81.59 & 50.59 & 81.62 & 49.73 & 81.62 \\
0.80 & \textbf{54.62} & 81.52 & 54.16 & 81.50 & 53.29 & 81.58 \\
\bottomrule
\end{tabular}}
\end{table}
\subsubsection*{Top-1/Top-2 substitution and the effect of $\kappa(\cdot)$.}
With the selected threshold $\tau_0=0.68$, the baseline Top-1 execution ratio is 48.41\% with a Top-1 accuracy of 81.53\%.
Table~\ref{tab:kappa_effect_cols} further shows that applying the proposed bitwidth-aware scaling $\kappa(\cdot)$ consistently shifts more tokens into the Top-1 path, improving the routing efficiency by up to $\sim$5\% in Top-1 rate compared to the unscaled case ($\kappa(\cdot)=1$), while the accuracy remains essentially unchanged across all tested settings.
These results validate our intuition that relaxing the switching criterion for higher-bit experts while tightening it for lower-bit experts better aligns routing decisions with hardware cost, enabling fewer Top-2 executions without incurring noticeable accuracy degradation.

\begin{table}[tb]
    \centering
    \caption{Resource consumption of deploying \placeh~on ZCU102 and U280.}
    \resizebox{.8\linewidth}{!}{
    \begin{tabular}{c|cccccc} 
    \toprule
    \textbf{Platform} & \textbf{Model}  & \textbf{DSPs} & \textbf{BRAMs} & \textbf{LUTs} & \textbf{Flip-Flop (FFs)} & \textbf{Power} \\ 
    \midrule
    ZCU102 & ViT-tiny & 1754 & 383 & 156.1K & 198.2K  & 9.83W \\ 
    U280 &  ViT-small & 2635 & 696.5 & 311.6K & 454.1K & 33.7W \\
    U280 &  ViT-base & 2385 & 958.5 & 297.44K & 418.5K & 32.9W \\ 
    \bottomrule
    \end{tabular}}
    \label{table:Resource}
\end{table}

\subsection{Comparison With Prior Transformer Accelerators}
Since we employed a unified kernel to ensure compatibility for executing both MoE and MLP layers, our accelerator can support both MoE models and standard ViT simply by switching the operation mode. Given that the same precision was used throughout, the optimal configurations for both components in the experiments were essentially identical. Consequently, we present the resource information in Table~\ref{table:Resource}. 

Given that our kernel design is decoupled from parallelism, the utilization of computational resources becomes the primary bottleneck. For the ZCU102 platform, we manually connected the IP cores in Vivado, which allowed for finer control over resource allocation and led to improved hardware utilization.
Despite U280's rich resources, the Vitis flow’s automatic placement, routing, and IP insertion can lead to congestion in multi-SLR designs. We therefore limit usage to two SLRs and balance their latency to improve frequency.

\subsubsection{Comparisons with V-MoE Baselines on GPUs (M$^3$ViT) and Edge-MoE}
Our main GPU comparison uses uniform INT8 for fair and reproducible benchmarking; mixed-precision is an optional optimization applied only to MoE experts and is evaluated separately in Section~\ref {sec:ablation}.

As shown in Table~\ref{table:M3vit}, our \placeh~accelerators achieve 68.7\% and 51.8\% of the GPU throughput for V-MoE-T and V-MoE-S, respectively, with absolute throughputs of 386.3 GOPS and 1004.3 GOPS. This performance gap is expected, as FPGAs inherently provide fewer compute units and lower memory bandwidth than GPUs. In return, \placeh~offers substantially higher energy efficiency: it achieves 38.639 GOPS/W (ZCU102, V-MoE-T) and 29.8 GOPS/W (U280, V-MoE-S), corresponding to 3.25$\times$ and 1.54$\times$ improvements over the GPU. Moreover, compared with Edge-MoE on ZCU102, \placeh~improves energy efficiency by 7.99$\times$, which we attribute primarily to the hardware-friendly quantization scheme that introduces negligible quantization/dequantization overhead.

For the larger V-MoE-B model, the absolute throughput gap becomes more pronounced, with our U280 implementation achieving 1000.3 GOPS compared to 4060.1 GOPS on the GPU. Notably, the energy efficiency on FPGA remains nearly constant across model scales (29.8 GOPS/W for V-MoE-S vs.\ 30.4 GOPS/W for V-MoE-B), indicating that FPGA efficiency is primarily bounded by architectural resource limits rather than model size. Therefore, under uniform-precision execution, lagging behind GPUs on larger models is expected; in the next section, we show that selectively introducing mixed precision in MoE experts can effectively mitigate this limitation.
\begin{table}[tbp]
\footnotesize
\centering 
\caption{Comparison with GPU and Edge-MoE\cite{sarkar2023edge} on V-MoE} 
\resizebox{\linewidth}{!}{
\begin{threeparttable}{
\begin{tabular}{l|c|c|c|c|c|c|c}
\toprule
\textbf{Attribute} & \multicolumn{3}{c|}{\textbf{M\(^3\)ViT}} & \textbf{Edge-MoE} & \multicolumn{3}{c}{\textbf{Ours} } \\ \midrule

\textbf{Platform} & \multicolumn{3}{c|}{Tesla V100S} & ZCU102 & ZCU102 & U280 & U280  \\ \hline
\textbf{Bit-width} & \multicolumn{3}{c|}{FP32} & $W^{16}A^{32}$ & INT8 & INT8 & INT8 \\ \hline
\textbf{Model} & VMoE-T & VMoE-S & VMoE-B &VMoE-T & VMoE-T & VMoE-S & VMoE-B\\ \hline
\textbf{Frequency (Mhz)} & 1245 & 1245 & 1245 & 300 & 300 & 250  & 250 \\ \hline
\textbf{Power (W)} & 47.37 & 66.61 & 92.08 & 14.54 & 9.83 & 33.7 & 32.9 \\ \hline
\textbf{Latency (ms)} & 4.27 & 5.78 & 8.65 & 34.64 & 6.47 & 9.16 & 35.19 \\ \hline
\textbf{Throughput (GOPS)} & 585.48 & 1591.69 & 4060.11 & 72.15 & 386.3 & 1004.3 & 1000.3\\ \hline
\textbf{Efficiency (GOPS/W)} & 12.36 & 23.89 & 44.09 & 4.83 & \textbf{38.639} & \textbf{29.8} &\textbf{30.4} \\ 
\bottomrule
\end{tabular}}
\end{threeparttable}}
\label{table:M3vit} 
\end{table}

\begin{table}[tbp] 
\caption{Comparison with Previous FPGA Implementations} 
\resizebox{\linewidth}{!}{
\begin{tabular}{l|c|c|>{\columncolor[gray]{0.95}}c|c|c|>{\columncolor[gray]{0.95}}c} 
\toprule
\textbf{Attribute} & \textbf{ViA~\cite{wang2022via}}& \textbf{HeatViT~\cite{dong2023heatvit}} & \textbf{\placeh-E} & \textbf{TECS'23 ~\cite{ye2023accelerating}} &\textbf{ASP-DAC'24~\cite{aspdac24_swat}} & \textbf{\placeh-C}\\
\midrule

\textbf{Model} & Swin-T & DeiT-S & ViT-T & BERT-B & Swin-T & ViT-S \\
\textbf{Platform} & U50 & ZCU102 & ZCU102 & U250 & U280 & U280 \\
\textbf{Bit-width} & FP16 & INT8 & INT8 & INT8 & INT8 & INT8 \\
\midrule

\textbf{Freq. (MHz)} & 300 & 300  & 300  & 300 & 200 & 250  \\ 
\textbf{Power (W)} & 29.6 & 10.697  & 9.83  & 77.168  & 32.24 & 33.7  \\
\midrule
\textbf{Latency (ms)} & - & 9.15 & 5.53 & - & - & 6.84 \\
\textbf{Thpt. (GOPS)} & 309.6  & 440.0  & \textbf{452.08} & 1800 & 309.1 & \textbf{1345.0}  \\ 
\textbf{Effi. (GOPS/W)} & 7.94 & 41.12 & \textbf{45.98} & 23.32 & 21.04 & \textbf{39.91} \\
\bottomrule
\end{tabular}} \label{table:vit compare} 
\end{table}

\begin{table*}[tb]
  \centering
  \caption{Kernel-level cycle breakdown under different routing/precision settings. Each row corresponds to a concrete kernel instance. The MSA stage is reported once (unchanged across settings) and is double-buffered with the MoE stage; thus, the block latency is lower-bounded by $\max(C_{\mathrm{MSA}}, C_{\mathrm{MoE}})$.}
  \label{tab:ablation_by_kernel}
  \resizebox{\linewidth}{!}{
  \begin{tabular}{l l | r r | l l | r}
    \toprule
    \textbf{Kernel} & \textbf{Op Type} &
    \textbf{DSPs} & \textbf{LUTs} &
    \textbf{Input1} & \textbf{Input2} &
    \textbf{Cycles} \\
    \midrule

    \multicolumn{7}{l}{\textbf{MSA stage (reference; double-buffered with MoE)}} \\
    \midrule
    Layernorm & Norm & 100 & 9440 & $(\#,D)$ & $(D)$ & 67980 \\
    QKV Linear & Linear & 852 & 28740 & $(\#,D)$ & $(D,3D)$ & 237754 \\ \hline
    Attention (QK/Softmax/AV) & MatMul+Softmax & 282 & 45938 & $(\#,D)$ & $(\#,D)$ & 124955 \\
    Projection & Linear & 312 & 10056 & $(\#,D)$ & $(D,D)$ & 226884 \\
    \midrule
    \multicolumn{7}{l}{\textbf{Shared MoE overhead (reported once; reused across settings)}} \\
    \midrule
    Layernorm & Norm & 100 & 9440 & $(\#,D)$ & $(D)$ & 67980 \\
    Gating / Router & Linear+Softmax & 261 & 14625 & $(\#,D)$ & $(D,E)$ & 33656 \\
    \midrule

    \multicolumn{7}{l}{\textbf{Expert GEMMs (explicit instances per setting)}} \\
    \midrule
    Expert GEMM-1 (FC1, Top-2) & Linear+GELU & \multirow{2}{*}{1097} & \multirow{2}{*}{36848} & $(\text{Tok}_e,D)$   & $(D,2D)$   & 227764 \\
    Expert GEMM-2 (FC2, Top-2) & Linear &  &  & $(\text{Tok}_e,2D)$ & $(2D,D)$   & 227740 \\ \hline
    Expert GEMM-1 (FC1, Mixed+Top-1) & Linear+GELU & \multirow{2}{*}{75} & \multirow{2}{*}{108542} & $(\text{Tok}_e',D)$   & $(D,2D)$   & 74032 \\
    Expert GEMM-2 (FC2, Mixed+Top-1) & Linear &  &  & $(\text{Tok}_e',2D)$ & $(2D,D)$   & 74020 \\
    \bottomrule
  \end{tabular}}

  \footnotesize{
\textit{Notation:} $\#$ denotes the number of tokens in a block, and $D$ is the hidden dimension (768 for VMoE-B). $\text{Tok}_e$ and $\text{Tok}_e'$ denote the token counts routed to expert $e$ under Top-2 and Top-1/dynamic routing, respectively. For latency estimation, token counts are averaged across experts for approximation.}
\end{table*}

\subsubsection{Comparisons with standard ViT baselines on FPGA-based Accelerators}
To facilitate comparison with prior works, we implemented the proposed \placeh~accelerators on FPGA platforms. The primary comparison metric is GOPS/W, highlighting energy efficiency improvements over conventional ViT implementations. 

Compared to MoE-ViT, the standard ViT implementation adopts pre-loaded weights to further reduce latency. Specifically, by eliminating runtime off-chip data access and leveraging double-buffering across kernels, the design achieves improved pipelining and reduced end-to-end latency. As shown in Table~\ref{table:vit compare}, in terms of latency, \placeh~can obtain 1.65$\times$ and 1.33$\times$ acceleration compared to HeatViT. Also, we can obtain a large energy efficiency improvement. Specifically, \placeh-E attains a 1.11$\times$ enhancement over the HeatViT, while \placeh-C attains 1.71$\times$ and 1.89$\times$ improvement when compared with the TECS'23\cite{ye2023accelerating} and ASP-DAC'24\cite{aspdac24_swat}.

\subsubsection{Kernel-Level Latency Analysis and Pipeline Implications}
\label{sec:ablation}

As shown in Table~\ref{tab:ablation_by_kernel}, the horizontal rules partition the block into \emph{four} execution groups within a single batch under our pipelined/double-buffered schedule: (i) LN+QKV, (ii) Attention+Projection, (iii) LN+Gating/Router, and (iv) Expert GEMM-1/2. 
Within each group, the listed kernels are executed sequentially, while different groups can be overlapped across pipeline stages; hence, the block latency is governed by the slower stage, i.e., $\max(C_{\mathrm{MSA}}, C_{\mathrm{MoE}})$. 
In the baseline (Top-2), the MoE stage is dominated by the expert GEMMs: Both expert GEMM-1/2 take 227.8\,k cycles, which is comparable to or larger than the MSA-side groups (e.g., QKV: 237.8\,k, attention: 125.0\,k, projection: 226.9\,k). Therefore, before optimization, the end-to-end block latency is effectively MoE-bound.

After applying mixed-precision (INT4/INT2) together with conditional Top-1 routing, the MoE latency is drastically reduced: the corresponding Expert GEMM-1/2 cycles drop to 74\,k, making $C_{\mathrm{MoE}}$ no longer the bottleneck. With the MoE stage shortened, the MSA stage becomes latency-dominant, which allows a more aggressive pipeline schedule: instead of overlapping the four MSA kernels in pairs, we can pipeline all four MSA components concurrently. This increased concurrency enables an effective batch size of $6$, yielding an overall latency reduction of approximately $1/3$.

\section{Conclusion}

In this work, we presented~\placeh, a full-stack acceleration framework for encoder-style MoE-ViTs on FPGA. Unlike prior decoder-oriented MoE optimizations, our design is tailored to the parallel execution characteristics of vision workloads and is built upon a deep co-design across routing, quantization, scheduling, and accelerator architecture. Specifically, we combine Expert-Centric Scheduling (ECS), a decoupled FPGA accelerator architecture, reparameterization-based post-training quantization, expert-wise mixed-precision allocation, and a confidence-aware dynamic Top-1/Top-2 routing mechanism into a unified system.

Experimental results demonstrate that this joint design effectively improves both efficiency and practicality for MoE-ViT inference on FPGA platforms. As a complete co-designed system, CoQMoE-FS achieves up to 29.8 GOPS/W on U280 and 38.639 GOPS/W on ZCU102, yielding 1.54$\times$--3.25$\times$ higher energy efficiency than GPU baselines and 7.99$\times$ over prior accelerators. Furthermore, the mixed-precision and dynamic-routing extensions further reduce the MoE workload by about 30\% with less than 5\% accuracy degradation. These results demonstrate the importance of jointly optimizing algorithmic sparsity and hardware execution when deploying encoder-style MoE-ViTs on resource-constrained accelerators.




\bibliographystyle{ACM-Reference-Format}
\bibliography{refs}

\end{document}